\documentclass[a4paper,11pt]{article}
\pdfoutput=1 

\usepackage{jcappub} 
\usepackage[T1]{fontenc}

\usepackage{subcaption}
\usepackage{amsfonts}
\usepackage{bbm}
\usepackage{siunitx}
\usepackage{physics}
\usepackage{xfrac}
\usepackage{xspace}
\usepackage{comment}
\usepackage{array}
\usepackage{multirow}
\usepackage{makecell}
\usepackage{booktabs}
\usepackage{tabularx}
\usepackage{lineno}
\usepackage{xcolor}
\usepackage{makecell}
\usepackage{orcidlink}
\usepackage{float}
\usepackage{varwidth}

\usepackage[normalem]{ulem}

\newcommand{\redmapper}{redMaPPer\xspace}

\newcommand{\dsigma}[1]{\texttt{dsigma}}

\defcitealias{Myles2021}{M21}

\def\pmb#1{\setbox0=\hbox{#1}%
    \kern-.025em\copy0\kern-\wd0
    \kern.05em\copy0\kern-\wd0
    \kern-.025em\raise.0433em\box0}

\def\ltsima{$\; \buildrel < \over \sim \;$}
\def\gtsima{$\; \buildrel > \over \sim \;$}
\def\simlt{\lower.5ex\hbox{\ltsima}}
\def\simgt{\lower.5ex\hbox{\gtsima}}
\def\p2Y{\;_2Y}
\def\m2Y{\;_{-2}Y}

\def\mk2{\mu {\rm K}^2}

\def\metacalibration{\tt Metacalibration\rm}
\def\redrock{\tt Redrock\rm}
\def\eromapper{eROMaPPer}

\usepackage{xcolor}

\title{Spectrotomographic Weak Lensing of redMaPPer Galaxy Clusters}

\emailAdd{dy9683@alumni.princeton.edu}
\emailAdd{jmyles@astro.princeton.edu}

\author[a]{{D.~Yushchenko},}
\author[a,b]{{J.~Myles},}
\author[a]{{A.~Amon},}
\author[c]{{S.~Bocquet},}
\author[c,d]{{D.~Gruen},}
\author[f]{{S.~Fu},}
\author[g]{{M.~Kluge},}
\author[g,h]{{E.~Bulbul},}
\author[i]{{J.~U.~Lange}\orcidlink{0000-0002-2450-1366},}
\author[j]{{Y.~Zhang},}
\author[k]{{J.~Aguilar},}
\author[l]{{S.~Ahlen}\orcidlink{0000-0001-6098-7247},}
\author[m]{{S.~BenZvi}\orcidlink{0000-0001-5537-4710},}
\author[n]{{F.~Beutler}\orcidlink{0000-0003-0467-5438},}
\author[o,p]{{D.~Bianchi}\orcidlink{0000-0001-9712-0006},}
\author[q]{{D.~Brooks},}
\author[r,s]{{A.~Carnero Rosell}\orcidlink{0000-0003-3044-5150},}
\author[k]{{T.~Claybaugh},}
\author[t]{{A.~de la Macorra}\orcidlink{0000-0002-1769-1640},}
\author[u,v]{{J.~E.~Forero-Romero}\orcidlink{0000-0002-2890-3725},}
\author[w,x,y]{{E.~Gaztañaga}\orcidlink{0000-0001-9632-0815},}
\author[z]{{Satya~{Gontcho A Gontcho}}\orcidlink{0000-0003-3142-233X},}
\author[aa]{{G.~Gutierrez},}
\author[ab,ac,ad]{{K.~Honscheid}\orcidlink{0000-0002-6550-2023},}
\author[ae]{{M.~Ishak}\orcidlink{0000-0002-6024-466X},}
\author[af]{{J.~Jimenez}\orcidlink{0000-0001-8528-3473},}
\author[ag]{{T.~Karim}\orcidlink{0000-0002-5652-8870},}
\author[ah]{{D.~Kirkby}\orcidlink{0000-0002-8828-5463},}
\author[k]{{A.~Kremin}\orcidlink{0000-0001-6356-7424},}
\author[q]{{O.~Lahav}\orcidlink{0000-0002-1134-9035},}
\author[k]{{A.~Lambert},}
\author[k]{{M.~Landriau}\orcidlink{0000-0003-1838-8528},}
\author[ai]{{L.~Le~Guillou}\orcidlink{0000-0001-7178-8868},}
\author[aj,ak]{{A.~Leauthaud}\orcidlink{0000-0002-3677-3617},}
\author[k]{{M.~E.~Levi}\orcidlink{0000-0003-1887-1018},}
\author[al,af]{{M.~Manera}\orcidlink{0000-0003-4962-8934},}
\author[j]{{A.~Meisner}\orcidlink{0000-0002-1125-7384},}
\author[am,af]{{R.~Miquel},}
\author[an]{{J.~Moustakas}\orcidlink{0000-0002-2733-4559},}
\author[x]{{S.~Nadathur}\orcidlink{0000-0001-9070-3102},}
\author[ao,ap]{{E.~Paillas}\orcidlink{0000-0002-4637-2868},}
\author[aq,ar,as]{{W.~J.~Percival}\orcidlink{0000-0002-0644-5727},}
\author[at]{{F.~Prada}\orcidlink{0000-0001-7145-8674},}
\author[au]{{I.~P\'erez-R\`afols}\orcidlink{0000-0001-6979-0125},}
\author[av]{{C.~Ravoux}\orcidlink{0000-0002-3500-6635},}
\author[aw]{{G.~Rossi},}
\author[ax,ay]{{L.~Samushia}\orcidlink{0000-0002-1609-5687},}
\author[az]{{E.~Sanchez}\orcidlink{0000-0002-9646-8198},}
\author[ba]{{C.~Saulder}\orcidlink{0000-0002-0408-5633},}
\author[k]{{D.~Schlegel},}
\author[bb,bc]{{M.~Schubnell},}
\author[bd]{{H.~Seo}\orcidlink{0000-0002-6588-3508},}
\author[k]{{J.~Silber}\orcidlink{0000-0002-3461-0320},}
\author[y,s]{{M.~Siudek}\orcidlink{0000-0002-2949-2155},}
\author[bc]{{G.~Tarl\'{e}}\orcidlink{0000-0003-1704-0781},}
\author[j]{{B.~A.~Weaver},}
\author[k]{{R.~Zhou}\orcidlink{0000-0001-5381-4372},}

\affiliation[a]{Department of Astrophysical Sciences, Princeton University, Princeton NJ 08544, USA}
\affiliation[b]{Brinson Prize Fellow}
\affiliation[c]{University Observatory, Faculty of Physics, Ludwig-Maximilians-Universit\"{a}t, Scheinerstr. 1, 81679 Munich, Germany}
\affiliation[d]{Excellence Cluster ORIGINS, Boltzmannstrasse 2, D-85748 Garching, Germany}
\affiliation[f]{SLAC National Accelerator Laboratory, 2575 Sand Hill Road, Menlo Park, CA 94025, USA}
\affiliation[g]{Max Planck Institute for Extraterrestrial Physics, Giessenbachstrasse 1, 85748 Garching, Germany}
\affiliation[h]{Faculty of Physics, Fakult\"at f\"ur Physik, Ludwig-Maximilians-Universit\"at, Scheinerstr. 1, 81679 M\"unchen, Germany}
\affiliation[i]{Department of Physics, American University, 4400 Massachusetts Avenue NW, Washington, DC 20016, USA}
\affiliation[j]{NSF NOIRLab, 950 N. Cherry Ave., Tucson, AZ 85719, USA}
\affiliation[k]{Lawrence Berkeley National Laboratory, 1 Cyclotron Road, Berkeley, CA 94720, USA}
\affiliation[l]{Department of Physics, Boston University, 590 Commonwealth Avenue, Boston, MA 02215 USA}
\affiliation[m]{Department of Physics \& Astronomy, University of Rochester, 206 Bausch and Lomb Hall, P.O. Box 270171, Rochester, NY 14627-0171, USA}
\affiliation[n]{Institute for Astronomy, University of Edinburgh, Royal Observatory, Blackford Hill, Edinburgh EH9 3HJ, UK}
\affiliation[o]{Dipartimento di Fisica ``Aldo Pontremoli'', Universit\`a degli Studi di Milano, Via Celoria 16, I-20133 Milano, Italy}
\affiliation[p]{INAF-Osservatorio Astronomico di Brera, Via Brera 28, 20122 Milano, Italy}
\affiliation[q]{Department of Physics \& Astronomy, University College London, Gower Street, London, WC1E 6BT, UK}
\affiliation[r]{Departamento de Astrof\'{\i}sica, Universidad de La Laguna (ULL), E-38206, La Laguna, Tenerife, Spain}
\affiliation[s]{Instituto de Astrof\'{\i}sica de Canarias, C/ V\'{\i}a L\'{a}ctea, s/n, E-38205 La Laguna, Tenerife, Spain}
\affiliation[t]{Instituto de F\'{\i}sica, Universidad Nacional Aut\'{o}noma de M\'{e}xico,  Circuito de la Investigaci\'{o}n Cient\'{\i}fica, Ciudad Universitaria, Cd. de M\'{e}xico  C.~P.~04510,  M\'{e}xico}
\affiliation[u]{Departamento de F\'isica, Universidad de los Andes, Cra. 1 No. 18A-10, Edificio Ip, CP 111711, Bogot\'a, Colombia}
\affiliation[v]{Observatorio Astron\'omico, Universidad de los Andes, Cra. 1 No. 18A-10, Edificio H, CP 111711 Bogot\'a, Colombia}
\affiliation[w]{Institut d'Estudis Espacials de Catalunya (IEEC), c/ Esteve Terradas 1, Edifici RDIT, Campus PMT-UPC, 08860 Castelldefels, Spain}
\affiliation[x]{Institute of Cosmology and Gravitation, University of Portsmouth, Dennis Sciama Building, Portsmouth, PO1 3FX, UK}
\affiliation[y]{Institute of Space Sciences, ICE-CSIC, Campus UAB, Carrer de Can Magrans s/n, 08913 Bellaterra, Barcelona, Spain}
\affiliation[z]{University of Virginia, Department of Astronomy, Charlottesville, VA 22904, USA}
\affiliation[aa]{Fermi National Accelerator Laboratory, PO Box 500, Batavia, IL 60510, USA}
\affiliation[ab]{Center for Cosmology and AstroParticle Physics, The Ohio State University, 191 West Woodruff Avenue, Columbus, OH 43210, USA}
\affiliation[ac]{Department of Physics, The Ohio State University, 191 West Woodruff Avenue, Columbus, OH 43210, USA}
\affiliation[ad]{The Ohio State University, Columbus, 43210 OH, USA}
\affiliation[ae]{Department of Physics, The University of Texas at Dallas, 800 W. Campbell Rd., Richardson, TX 75080, USA}
\affiliation[af]{Institut de F\'{i}sica d’Altes Energies (IFAE), The Barcelona Institute of Science and Technology, Edifici Cn, Campus UAB, 08193, Bellaterra (Barcelona), Spain}
\affiliation[ag]{Department of Astronomy \& Astrophysics, University of Toronto, Toronto, ON M5S 3H4, Canada}
\affiliation[ah]{Department of Physics and Astronomy, University of California, Irvine, 92697, USA}
\affiliation[ai]{Sorbonne Universit\'{e}, CNRS/IN2P3, Laboratoire de Physique Nucl\'{e}aire et de Hautes Energies (LPNHE), FR-75005 Paris, France}
\affiliation[aj]{Department of Astronomy and Astrophysics, UCO/Lick Observatory, University of California, 1156 High Street, Santa Cruz, CA 95064, USA}
\affiliation[ak]{Department of Astronomy and Astrophysics, University of California, Santa Cruz, 1156 High Street, Santa Cruz, CA 95065, USA}
\affiliation[al]{Departament de F\'{i}sica, Serra H\'{u}nter, Universitat Aut\`{o}noma de Barcelona, 08193 Bellaterra (Barcelona), Spain}
\affiliation[am]{Instituci\'{o} Catalana de Recerca i Estudis Avan\c{c}ats, Passeig de Llu\'{\i}s Companys, 23, 08010 Barcelona, Spain}
\affiliation[an]{Department of Physics and Astronomy, Siena University, 515 Loudon Road, Loudonville, NY 12211, USA}
\affiliation[ao]{Instituto de Estudios Astrof\'isicos, Facultad de Ingenier\'ia y Ciencias, Universidad Diego Portales, Av. Ej\'ercito Libertador 441, Santiago, Chile}
\affiliation[ap]{Steward Observatory, University of Arizona, 933 N. Cherry Avenue, Tucson, AZ 85721, USA}
\affiliation[aq]{Department of Physics and Astronomy, University of Waterloo, 200 University Ave W, Waterloo, ON N2L 3G1, Canada}
\affiliation[ar]{Perimeter Institute for Theoretical Physics, 31 Caroline St. North, Waterloo, ON N2L 2Y5, Canada}
\affiliation[as]{Waterloo Centre for Astrophysics, University of Waterloo, 200 University Ave W, Waterloo, ON N2L 3G1, Canada}
\affiliation[at]{Instituto de Astrof\'{i}sica de Andaluc\'{i}a (CSIC), Glorieta de la Astronom\'{i}a, s/n, E-18008 Granada, Spain}
\affiliation[au]{Departament de F\'isica, EEBE, Universitat Polit\`ecnica de Catalunya, c/Eduard Maristany 10, 08930 Barcelona, Spain}
\affiliation[av]{Universit\'{e} Clermont-Auvergne, CNRS, LPCA, 63000 Clermont-Ferrand, France}
\affiliation[aw]{Department of Physics and Astronomy, Sejong University, 209 Neungdong-ro, Gwangjin-gu, Seoul 05006, Republic of Korea}
\affiliation[ax]{Abastumani Astrophysical Observatory, Tbilisi, GE-0179, Georgia}
\affiliation[ay]{Department of Physics, Kansas State University, 116 Cardwell Hall, Manhattan, KS 66506, USA}
\affiliation[az]{CIEMAT, Avenida Complutense 40, E-28040 Madrid, Spain}
\affiliation[ba]{Max Planck Institute for Extraterrestrial Physics, Gie\ss enbachstra\ss e 1, 85748 Garching, Germany}
\affiliation[bb]{Department of Physics, University of Michigan, 450 Church Street, Ann Arbor, MI 48109, USA}
\affiliation[bc]{University of Michigan, 500 S. State Street, Ann Arbor, MI 48109, USA}
\affiliation[bd]{Department of Physics \& Astronomy, Ohio University, 139 University Terrace, Athens, OH 45701, USA}

\affilfalse
\renewcommand\afterAuthorSpace{\par\medskip\noindent\hspace{0.28cm}Affiliations are listed in the Appendix.}
\abstract{
We present a first detection of a stacked weak gravitational lensing measurement over a large sky area using source galaxies with exclusively spectroscopic redshifts. With shape measurements from the Dark Energy Survey Year 3 sample and spectroscopic redshifts from the Dark Energy Spectroscopic Instrument Data Release 2 for approximately 1.5 million source galaxies, we measure the excess surface density around \redmapper{} galaxy clusters and groups  with a signal-to-noise ratio of 29, compared to 45 for conventional photometric weak lensing. \textit{Spectrotomographic} lensing eliminates two important sources of systematic uncertainty in photometric weak lensing: source photometric redshift errors and contamination by cluster members.  We directly compare the two lensing measurements across a range of lens redshifts and richnesses without requiring representative spectroscopy of the photometric source sample. We find consistency between the measurements with an overall amplitude ratio of $1.00\pm0.05$. Our results highlight the potential of combining wide-area imaging and spectroscopic surveys to obtain complementary weak lensing measurements and to empirically test photometric weak lensing calibration as the systematic requirements of cosmological analyses become increasingly stringent.
}

\begin{document}
\maketitle
\flushbottom

\section{Introduction}
\label{sec:intro}

Weak gravitational lensing measurements from wide-area imaging surveys rely on photometric estimates of the redshifts of source galaxies \citep[e.g.,][]{Mandelbaum2017}. Accurate knowledge of the source redshift distributions is essential to relate the observed gravitational shear to the underlying matter distribution, and hence to infer cosmological parameters and calibrate the masses of galaxies and galaxy clusters \citep[e.g.,][]{NewmanGruen2022}. Indeed, photometric redshift calibration is among the leading systematic challenges for current weak lensing surveys \citep{wright2025, Yin2025, dalal_hyper_2023, li_hsc_2023}. The increasing overlap of wide-area imaging and highly multiplexed \citep[e.g.,][]{DESI_DR1_2025, deJong2019, Takada2014} spectroscopic surveys presents an opportunity to measure weak lensing without relying on 
photometric source redshifts. In this work, we demonstrate the feasibility of stacked weak gravitational lensing using exclusively spectroscopic source redshifts and investigate its utility as an empirical test of the calibration of photometric weak lensing.

In the context of galaxy cluster cosmology, weak gravitational lensing plays a central role in calibrating the masses of galaxy clusters \citep{von_der_Linden_2014}. Uncertainties in the redshift distributions of source galaxies propagate directly into uncertainties in the inferred cluster masses 
\citep{von_der_Linden_2014, Bocquet2024}. A related challenge is the contamination of the source galaxy sample by galaxies physically associated with the lens, which dilutes the measured lensing signal 
\citep{Varga_2019}. Considerable effort has therefore been devoted to developing methods to mitigate these systematic effects \citep[e.g.,][]{Medezinski2007, Mandelbaum2010, Applegate2014, 
Hoekstra2015, Umetsu2014}. As the statistical power of weak lensing measurements increases with Stage IV surveys, including the Vera C. Rubin Observatory Legacy Survey of Space and Time (LSST), increasingly stringent requirements are placed on the calibration of these systematic effects \citep{desc_srd}. Developing complementary measurement approaches with different limiting uncertainties is therefore particularly valuable.

Measuring weak gravitational lensing using source galaxies with spectroscopic redshifts offers one such approach. Spectroscopic redshifts enable us to circumvent uncertainties associated with source photometric redshift calibration and to identify and exclude source galaxies physically associated with the lens. However, obtaining such spectroscopic coverage for large galaxy samples is observationally expensive.  Previous work demonstrated the feasibility of this approach, termed `spectrotomographic lensing,' for individual massive galaxy clusters using dense spectroscopic coverage of the cluster field \citep{DellAntonio2020, Sohn2026}. Here, we explore a different regime of spectrotomographic lensing, stacking large samples of optically selected galaxy clusters and groups and using spectroscopy from wide-area surveys, without requiring dedicated observations of individual systems. While the smaller number density of spectroscopic source galaxies comes at the cost of statistical precision, this approach offers a measurement with reduced systematic uncertainties relative to conventional photometric weak lensing.

Beyond providing an alternative measurement of the matter distribution around galaxies and clusters, spectrotomographic lensing offers an opportunity to empirically test the calibration of photometric weak lensing. Importantly, unlike conventional spectroscopic calibration of ensemble photometric redshift distributions \citep{Yin2025, Wright2025b, Rau_2023}, 
this approach does not require the spectroscopic source sample to be representative of the photometric source population \citep{GruenBrimioulle2017,McCullough2024, Zhen2026, Mylesinprep}. Complementary approaches to validating and constraining source galaxy redshift distributions include clustering redshifts \citep[e.g.,][]{Newman2008, desy6_wz} and shear-ratio measurements \citep[][]{Jaintaylor2003, Sanchez_2022}. Similar to shear-ratio tests, we exploit the dependence of the lensing on source galaxy redshifts, but we compare measurements of  excess surface density profiles, $\Delta\Sigma$, inferred using photometric and spectroscopic source samples. In the absence of unaccounted for systematic effects, the two measurements should recover consistent profiles, provided that differences in the effective weighting of the lens population are accounted for. This comparison therefore provides an empirical test of the calibration of the lensing data \citep[see also,][]{2022Leauthaud, Amon2023, 2025Heydenreich}; it is sensitive to the combined impact of source photometric redshift errors and cluster member contamination. More generally, spectrotomographic lensing illustrates the utility of constructing weak lensing samples with reduced systematic uncertainties, at the expense of statistical precision \citep[see also, e.g.,][]{McCullough2026, DeRose2026}.

Our aims in this work are two-fold: (I) To demonstrate the feasibility of stacked spectrotomographic weak lensing using existing wide-area imaging and spectroscopic surveys, and to establish the statistical precision achievable across a range of lens redshifts and richnesses. And (II) to investigate the utility of spectrotomographic lensing as an empirical test of photometric weak lensing calibration. To this end, we combine galaxy shape measurements from the Dark Energy Survey Year 3 \citep[DES Y3,][]{Gatti2021} with spectroscopic redshifts from the Dark Energy Spectroscopic Instrument Data Release 2 \citep[DESI DR2,][]{desi_dr2_inprep}, yielding a sample of approximately 1.5 million source galaxies with spectroscopic redshifts. We measure the stacked excess surface density around approximately 44,600 optically selected \redmapper{} galaxy clusters and groups \citep{Kluge2024}, extending spectrotomographic lensing to low-richness systems ($\lambda \geq 5$). To the best of our knowledge, this constitutes the first detection of stacked spectrotomographic weak lensing of galaxy clusters and groups using wide-area survey spectroscopy. We compare the photometric and spectrotomographic lensing measurements as a function of lens richness, lens redshift, and source tomographic bin. In this work, we focus on establishing the feasibility of these measurements and testing their overall consistency.

We describe the datasets used in this work in \S \ref{sec:data} and our lensing measurement methodology in \S \ref{sec:methods_lensing}. In \S \ref{sec:results_lensing}, we present our excess surface density measurements and compare the results obtained using photometric and spectroscopic source samples. We discuss the implications and future applications of spectrotomographic lensing in \S \ref{sec:discussion} and summarize our conclusions in \S \ref{sec:conclusion}.

Throughout this work, we refer to weak lensing measurements using source galaxies characterized by photometric redshift distributions as photometric lensing, and those using individual spectroscopic source redshifts as spectrotomographic lensing. We assume a flat $\Lambda\mathrm{CDM}$ cosmology with $\Omega_{\text{m}} = 0.3, H_0 = 70 \mathrm{\,km \, s^{-1}\, Mpc^{-1}}$.

\section{Data}
\label{sec:data}

\begin{figure}
  \hspace*{0.1cm}
  \centering
  \includegraphics[width=0.9\textwidth]{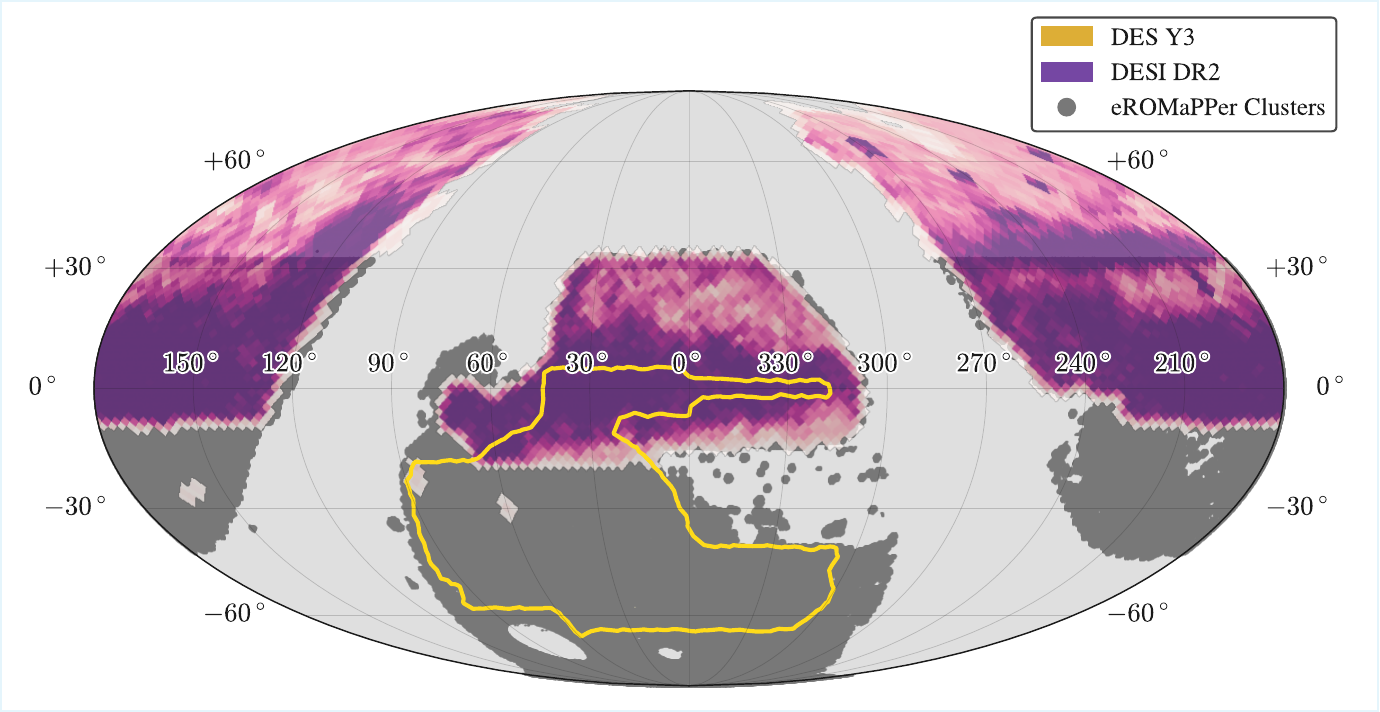}%
  \caption[Galaxy surveys]{Datasets used in this work. The lensing analysis of this work characterizes galaxy clusters identified from Legacy Survey imaging. In this work, we combine the Dark Energy Survey Year 3 (DES Y3) galaxy sample and the Dark Energy Spectroscopic Instrument Data Release 2 (DESI DR2) datasets to produce a background galaxy sample with spectroscopic redshifts. In practice, our primary analysis therefore relies upon the equatorial region where DES and DESI overlap.
  }
  \label{fig:surveys-data}
\end{figure}

\begin{figure*}
   \centering
   \hspace*{0.6cm}\includegraphics[width=0.9\textwidth]{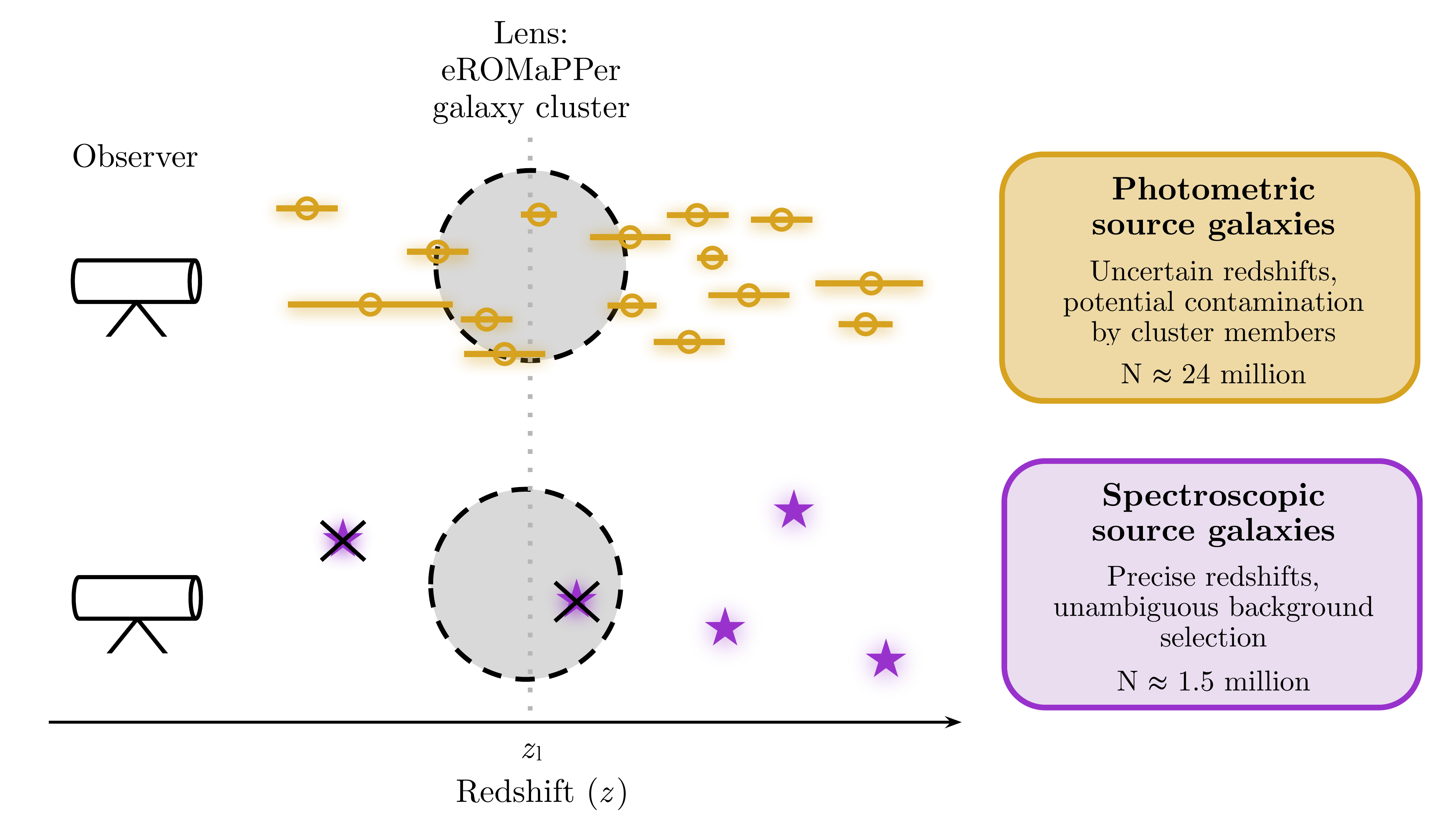}
   
   \vspace{0.1cm} 
   
   \hspace*{0.1cm}
   \includegraphics[width=1\textwidth]{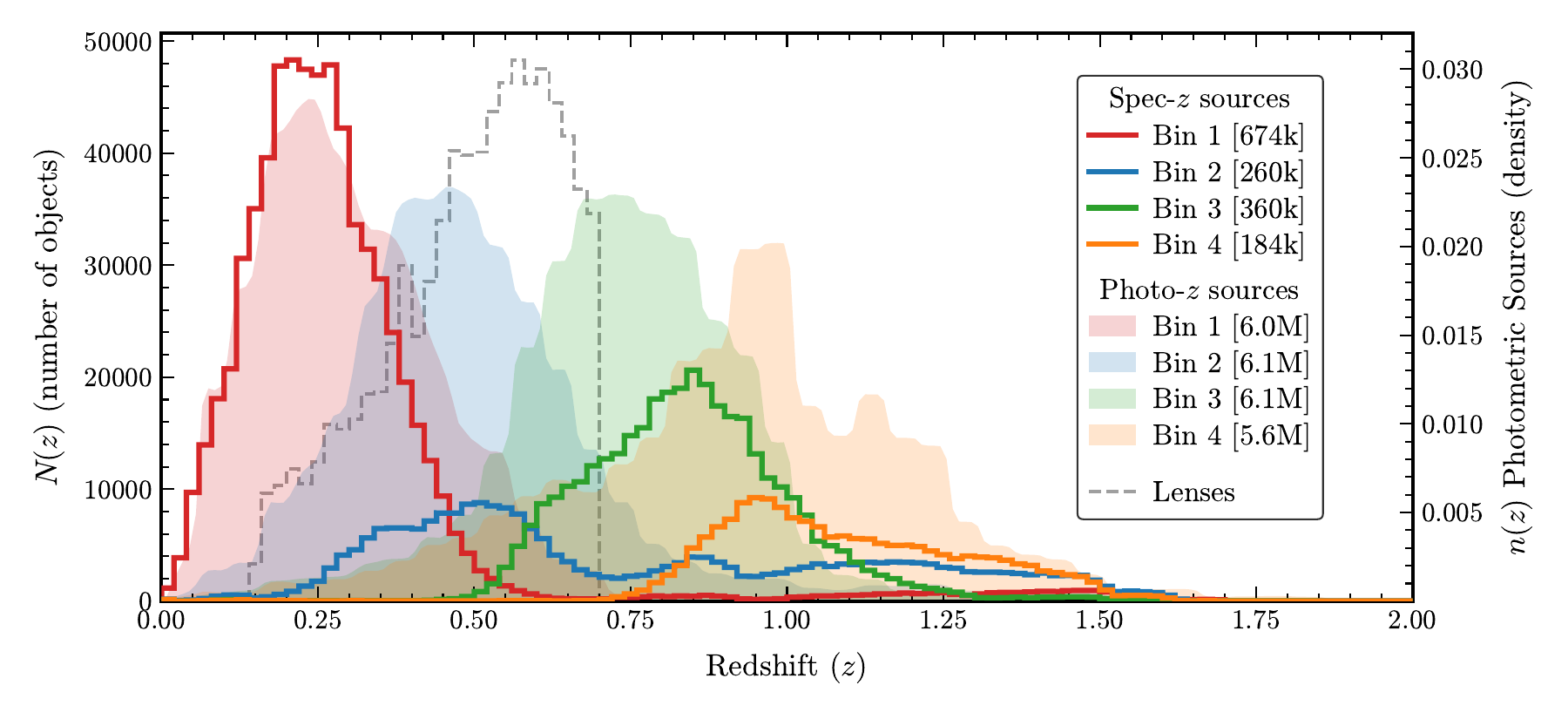}%
   \vspace{-0.5cm}
  \caption[Source and lens redshift distributions]{Schematic illustration of photometric and spectrotomographic weak lensing (top) and redshift distributions of the lens and source galaxy samples used in this work (bottom). The 24 million DES photometric source galaxies used here (gold circles) have uncertain redshifts, leading to potential contamination by galaxies physically associated with the lens. Spectroscopic DESI$\cross$DES sources  (purple stars) enable the direct identification and exclusion of foreground and cluster member galaxies (crosses), albeit for a substantially smaller source galaxy sample (1.5 million).
  The bottom panel shows the redshift distributions of the photometric (filled histograms) and spectroscopic (unfilled histograms) source samples in each of the four DES Y3 tomographic bins, alongside the lens redshift distribution (gray dashed line). Note that the spectroscopic sample is not representative of the photometric source population. Source bin 1 is excluded from photometric lensing measurements due to its substantial redshift overlap with the lens sample, but it can be utilized for spectrotomographic lensing.
 }
  \label{fig:nz-phot-spec}
\end{figure*}

Our analysis relies on three primary catalogs: the \eromapper{} galaxy cluster catalog used as lenses in our lensing measurements, the DES Y3 weak lensing shape catalog used as sources in our lensing measurements \citep{Gatti2021}, and the DESI DR2 catalog cross-matched to these catalogs. The intersection of DES Y3 and DESI DR2 is used to enable the spectrotomographic lensing analysis in the main paper. The intersection of \eromapper{} brightest cluster galaxies with DESI DR2 is used for an analysis of \redmapper{} photometric redshift performance in Appendix \ref{sec:app_photoz_redmapper}. We outline details on these catalogs and their use in this work in the following subsections.

\subsection{Photometric Source Galaxy Catalog: Dark Energy Survey Year 3}

The lensing source galaxies in this work come from the Dark Energy Survey (DES) \citep{2016MNRAS.460.1270D}. DES observed approximately 5,000 square degrees of the southern sky with the 570-megapixel Dark Energy Camera mounted on the 4-meter Blanco telescope at the Cerro Tololo Inter-American Observatory in Chile. Over the six-year survey from 2013-2019, DES observed $>$ 400 million galaxies \citep[e.g., ][]{Kluge2024, McClintock2019}. In this work, the base catalog of lensing source galaxies contains 100,204,026 galaxies identified from the first three years of the survey \citep[DES Y3]{Gatti2021}. DES Year 3 (DES Y3) uses \metacalibration\ for its galaxy catalog shear measurement  \citep{Gatti2021, huff2017metacalibrationdirectselfcalibrationbiases}. Of the DES Y3 identified galaxies, 23,755,189 lie in the region of overlap with our spectroscopic dataset. As shown in Figure \ref{fig:surveys-data}, the overlap of the predominantly southern DES data with the predominantly northern DESI survey lies along the equatorial region of the southern galactic cap. Within this overlap region, we identify 1,478,627 DES Y3 source galaxies having also DESI spectroscopic redshifts (see Table \ref{tab:lens_source_counts}). The DES Y3 shape catalog is split into four tomographic bins, each with an estimated redshift distribution $n(z)$ from \citet[][hereafter \citetalias{Myles2021}]{Myles2021}. These redshift distributions are shown as filled histograms in the bottom panel of Figure \ref{fig:nz-phot-spec}.  

\subsection{Spectroscopic Galaxy Catalog: Dark Energy Spectroscopic Instrument Data Release 2}

The galaxy spectroscopic redshifts used in this work are predominantly from the forthcoming DESI DR2. DESI recently completed a five-year spectroscopic survey to produce a three-dimensional map of the structure of the universe from $z=0$ to $z \approx 4$ \citep[DESI;][]{Snowmass2013.Levi,Corrector.Miller.2023,DESI2023a.KP1.SV,DESI2023b.KP1.EDR, DESI_DR1_2025}. Mounted on the 4-meter Mayall telescope of Kitt Peak National Observatory (KPNO), the Dark Energy Spectroscopic Instrument has a 3.2-degree diameter field-of-view multiplexed with 5,000 robotic fibers to enable optical spectroscopy for tens of millions of objects over the five-year survey. DESI uses spectroscopic targets identified from 14,000 square degrees of broadband optical and near-infrared imaging from the DESI Legacy Imaging Surveys \citep{Dey2019}. Figure~\ref{fig:surveys-data} shows in purple a density plot of the positions of the spectroscopically observed galaxies used in the weak lensing analysis of this work.

The outlined histograms in the bottom panel of Figure \ref{fig:nz-phot-spec} show the redshift distributions of DESI DR2 galaxies cross-matched to the DES Y3 source galaxy catalog in each of the four tomographic bins. We emphasize that the photometric and spectroscopic redshift distributions shown in Figure  \ref{fig:nz-phot-spec} are not expected to agree --- the spectroscopic sample observed by DESI is not representative of the photometric source sample selected by DES due to selection bias. Rather, the spectroscopic sample selection is determined by the combination of the DESI sample selection criteria \citep{desi_bgs, desi_lrg, desi_elg}, the probabilistic fiber assignment procedure constrained by physical limitations in fiber configuration \citep{DESI2016b.Instr, FocalPlane.Silber.2023,FiberSystem.Poppett.2024}, and the criterion of successfully obtaining a redshift from observed spectra with the \redrock\ redshift algorithm \citep{Spectro.Pipeline.Guy.2023}. 

From the DESI DR2 dataset, we apply selection criteria to yield a sample of high-confidence redshifts following the quality cuts defined in \citet{Ross2025}. Having applied these quality cuts, we otherwise neglect the impact of catastrophic biases in spectroscopic redshifts from DESI. 

The redshifts we have available for use in spectrotomographic lensing are drawn from the main DESI Bright Galaxy Survey (BGS), Luminous Red Galaxy (LRG), and Emission Line Galaxy (ELG) samples. The magnitude-limited Bright Galaxy Survey (BGS) is projected to observe $\sim10$ million galaxies with a median redshift of 0.2 for when moonlight prevents observation of fainter, baseline, targets \citep{DESI2016a.Science}. Luminous red galaxies (LRGs) are measured up to redshift 1.0, and extend the BOSS LRG survey in redshift and survey footprint. Emission line galaxies (ELGs) probe the universe up to redshift 1.7, targeting bright [OII] emission.  Thus, the types of source galaxies we use vary significantly as a function of redshift. As a result, at any given redshift, the galaxy population used for \textit{photometric} lensing measurements is more diverse than that used for spectrotomographic lensing, which we discuss in further detail in \S \ref{sec:discussion}.

The overlap regions of DES Y3 with DESI DR2 and of DES Y3 with the lens catalog are defined using a \texttt{HEALPix} map with resolution set by parameter \texttt{NSIDE=64}. The match radius used to identify DES Y3 source galaxies with DESI spectroscopic redshifts is $1''$.

\subsection{Lens Catalog: \eromapper{} Galaxy Clusters}
\label{sec:galaxy_clusters}
We use the \eromapper{} blind-mode galaxy cluster catalog as lenses in our analysis to measure cluster excess surface density. The \eromapper{} cluster catalog \citep{Kluge2024} was created using the \redmapper{} algorithm in `blind-mode' (i.e., without X-ray position priors) and across the full DESI Legacy Imaging Surveys Data Release 10 \citep{Dey2019}. Here, we use the catalog created using the $grz$ filter band combinations.
The cluster-finding algorithm used to construct the sample in this work, \eromapper{}, is an optimized version of the red-sequence Matched-filter Probabilistic Percolation (\redmapper) algorithm -- a leading method for detecting and measuring galaxy clusters with imaging survey data \citep{Rykoff2014}. 

We apply the following selection to the \eromapper{} cluster catalog to reduce false-positive and low-quality detections: $0.15 \leq z_{\lambda} \leq 0.7$, $5 \leq \lambda_{\mathrm{norm}} \leq 200$, $z_{\lambda} \leq z_{V_{\mathrm{lim}}, 0.2 L^{\star}}$, \texttt{MASKFRAC} $< 0.2$. Here, $z_{\lambda}$ is the photometric redshift of the lens, $\lambda_{\mathrm{norm}}$ is the standard redMaPPer richness, scaled by a richness scaling factor depending on filter-band combination and minimum galaxy luminosity (in this work we refer to $\lambda_{\mathrm{norm}}$ as $\lambda$), and $z_{V_{\mathrm{lim}},0.2 L^{\star}}$ is the limiting redshift corresponding to the volume limit within which $0.2L^\star$ cluster galaxies can be detected \citep{Kluge2024}. \texttt{MASKFRAC} is the percentage of a target's detection area that is obscured by image artifacts, bright stars, or other data quality issues.
We additionally remove all lenses within 1 Mpc of the combined survey footprint edge to eliminate survey boundary effects. 

With these cuts we have 44,680 lenses in the photometric lensing [DES Y3 (DESI overlap)] case, and 44,617 lenses in the spectrotomographic lensing (DES Y3 $\cross$ DESI DR2) case as shown in Table \ref{tab:lens_source_counts}. The difference of 63 fewer lenses in the spectrotomographic lensing case corresponds to clusters with no valid spectroscopic source background pairs. These clusters receive zero systematic lens weights ($w_{\mathrm{sys,l}}$, Eqn. \ref{eqn:wsys}) in the photometric lensing measurement as well.

We note that our lower richness cut value (5) inevitably contributes highly projected systems to our sample, as found in \citet{Myles2021a, Myles2025}. We adopt this selection because our science goal of illustrating the feasibility and usefulness of spectrotomographic lensing can in principle make use of halos down to the galaxy-galaxy lensing mass regime. The redshift distribution of our \eromapper{} cluster sample after these cuts is shown as the gray dashed histogram in the bottom panel of Figure \ref{fig:nz-phot-spec}. 

\subsection{Lens Random Catalog: \eromapper{} Randoms}

We generate a set of random positions with the same ensemble property distributions as the clusters in our analysis to account for spatially dependent observational systematics in the shape correlation signal. Since our analysis includes lensing of clusters binned by richness and redshift, we reproduce variations in the joint redshift and richness distribution of our clusters over the survey footprint in our random catalog. 

We generate a random cluster catalog that has the same richness and redshift distribution of the data catalog by randomly sampling richness-redshift ({${\lambda,z_\lambda}$}) pairs from the data catalog. To ensure that the random catalog correctly samples the survey volume, we utilize the redshift mask. Specifically, after sampling a cluster from the cluster catalog, we randomly sample a position $({\alpha, \delta})$ for the random point. If the cluster redshift $z_\lambda$ is larger than the maximum redshift ($z_\mathrm{vlim}$) at which the cluster can be detected at that position, we draw a new $({\alpha, \delta})$, repeating the procedure until the cluster is assigned a position consistent with the cluster properties (up to a maximum of 1,000 trials). In all, we sample with replacement each real cluster $n_\mathrm{samp}\sim$ 1,000 times to ensure that any correlation measurements we make are not affected by noise in the random catalog.
The use of these randoms is described further in \S \ref{sec:methods_lensing}.

\subsection{Data combinations used in this work}

We perform measurements for the combinations of data outlined in Table \ref{tab:lens_source_counts}. The primary analysis consists of comparing two lensing analyses. First, the lensing with the photometric source galaxy sample, DES Y3 with the DESI footprint overlap (second row in Table \ref{tab:lens_source_counts}). Second, the lensing with the spectroscopic source galaxy sample, DES Y3 $\cross$ DESI DR2 (third row in Table \ref{tab:lens_source_counts}).  The first row in Table \ref{tab:lens_source_counts} shows the photometric sources from DES Y3 with no footprint overlap. These primary analyses probe the impact of removing photometric redshift uncertainty in the source galaxies, but not in the lens clusters and groups. We characterize the photometric redshifts of the lens clusters and groups in a secondary analysis in Appendix \ref{sec:app_photoz_redmapper}. 

\begin{table*}
    \centering
    \begin{tabular}{c|l c c c c}
        \hline
         \textbf{Lenses} & \multicolumn{5}{c}{\textbf{Sources}} \\
        \cline{1-6}
          & \textbf{Sample} & \textbf{Bin 1} & \textbf{Bin 2} & \textbf{Bin 3} & \textbf{Bin 4} \\
        \hline
        - & DES-Y3 & 24,882,718 & 25,224,643 & 24,831,367 & 25,265,298 \\
        44,680 & DES-Y3 (DESI overlap) & 6,023,862 & 6,060,335 & 6,110,906 & 5,560,086 \\
        44,617 & DES-Y3 $\times$ DESI DR2 & 674,319 & 260,250 & 359,810 & 184,248 \\
        \hline
    \end{tabular}
    \caption{Number of objects in the lens (galaxy cluster/group) and source (galaxy) samples for the combinations of the catalogs used in this work. Our primary analysis consists of comparing lensing with photometric [DES Y3 (DESI overlap)]  vs. spectroscopic (DES Y3 $\times$ DESI DR2) source galaxy samples.}
    \label{tab:lens_source_counts}
\end{table*}

\section{Cluster Lensing Measurement Formalism}\label{sec:methods_lensing}
\subsection{Excess surface density}

In weak lensing the observable quantity ,gravitational shear $\gamma_t(R)$, is an effect of a projected mass distribution $\Sigma(R)$, the physical quantity of interest. The tangential shear profile can be expressed as 

\begin{equation}
\label{eqn:tangential_shear}
    \gamma_{\rm t}(R) = \frac{\Delta\Sigma(R)}{\Sigma_{\mathrm{crit}}},
\end{equation}
for a projected radius $R$ perpendicular to the line of sight. In this work we use shear rather than reduced shear, a choice whose impact is relatively minor given that our work is primarily concerned with the ratio of excess surface density measurements rather than the absolute value in excess surface density. Excess surface density $\Delta\Sigma$ is expressed as 
\begin{equation}
    \Delta\Sigma(R) = \bar{\Sigma} (<R) - \Sigma(R),
\end{equation}
where $\Sigma(R)$ is the mass density integrated along the line of sight at radius $R$, and $\bar{\Sigma}(<R)$ is the average surface mass density within $R$. 
The critical surface density $\Sigma_\mathrm{crit}$ for a lens-source pair is defined as

\begin{equation}
\label{eqn:sigma_crit}
    \Sigma_\mathrm{crit} (z_{\rm l}, z_{\rm s}) = \frac{c^2}{4\pi G} \frac{D_{\rm s}}{D_{\rm l} D_{\rm ls}},
\end{equation}
given redshifts $z_i$, and angular diameter distances $D_i$ for lens $\text{l}$ and source $\text{s}$, the speed of light $c$, and the gravitational constant $G$. The inverse critical surface density is $\Sigma_{\text{crit}}^{-1} = 1/\Sigma_{\text{crit}}$. For a source sample with ensemble redshift distribution $n(z)$ normalized to unit area under the curve, the weighted-average inverse critical surface density is,
\begin{equation}
    \label{eqn:sigma_crit_effective}
    \langle {\Sigma}_{\rm crit}^{-1} (z_{\rm l}) \rangle = \int_{z_{\rm l}}^{\infty} dz_{\rm s}n(z_{\rm s}) \Sigma_{\rm crit}^{-1}(z_{\rm l}, z_{\rm s}).
\end{equation}
The inverse critical surface density $\Sigma_\mathrm{crit}^{-1}$ sets the amplitude of tangential shear given some fixed excess surface density. In this work we define an effective inverse critical surface density for the case of photometric and spectrotomographic lensing as,

\begin{equation}
\label{eqn:sigma_crit_eff_cases}
  \Sigma_{\text{crit, eff.}}^{-1}({\rm l}, {\rm s}) =
    \begin{cases}
      \langle \Sigma_{\rm crit}^{-1} \rangle (z_{\rm l})= \displaystyle\int_{z_{\rm l}}^{\infty} dz_{\rm s}\, n_{i}(z_{\rm s})\, \Sigma_{\rm crit}^{-1}(z_{\rm l}, z_{\rm s}), &  \text{phot. src lensing, } {\rm s} \in \text{bin } i,\\[10pt]
      \Sigma_{\rm crit}^{-1}(z_{\rm l}, z_{\rm s}), & \text{spec. src lensing}.
    \end{cases}
\end{equation}
We use the \dsigma{} software package to measure cluster lensing and apply corrections to yield an optimized and unbiased estimator for $\Delta\Sigma$  accounting for selection effects in the lens and source galaxy samples \citep{Lange2022}. Our estimator for excess surface density accounting for necessary corrections is given by the following equation,

\begin{equation}
\label{eqn:delta_sigma_estimator}
\widehat{\Delta \Sigma} = \frac{b}{ \bar{R_{\rm t}}} \left[ \frac{\sum\limits_{\rm l} \left( w_{\text{sys,} \rm l} \left(  \sum\limits_{\rm s} w_{\rm s}  e_{\rm t} \Sigma_{\text{crit, eff.}} \right) \right)}{\sum\limits_{\rm l} \left( w_{\text{sys,} \rm l} \left(\sum\limits_{\rm s} w_{\rm s} \right) \right)} \right] - \left( \Delta \Sigma \right)_{\text{rand}},
\end{equation}
where $\Sigma_{\text{crit, eff.}} \equiv 1/\Sigma^{-1}_{\text{crit, eff.}}$ is given by Eqn. \ref{eqn:sigma_crit_eff_cases}. A notable consequence of this definition is that in the case of conventional photometric lensing, every source $\rm s$ in a given tomographic bin $i$ around a given lens $\rm l$ is assigned the same bin-averaged lensing efficiency, whereas in spectrotomographic lensing each lens-source pair is assigned an individual lensing efficiency.

We use only sources sufficiently behind the lenses with a threshold $z_{\rm s} - z_{\rm l} > 0.1$. In the case of photometric lensing, we use source bin lower edges from \citetalias{Myles2021} (0.0, 0.358, 0.631, 0.872) as a substitute for $z_{\rm s}$ to determine if a source is sufficiently behind a lens, whereas for spectrotomographic lensing we use the individual source galaxy spectroscopic redshifts $z_{\rm s}$. The weights and correction factors in this estimator are defined as follows.

\begin{enumerate}
\item Source weights: $$w_{\rm s} \equiv \frac{w_{\rm s, \text{Gatti et al.}}}{\Sigma_{\text{crit, eff.}}^{2}(\rm l, \rm s)} $$ is the source galaxy weight. Here $w_{\rm s, \text{Gatti et al.}}$ is an inverse-variance weight for each source minimizing variance in shear measurement due to uncertainty in source galaxy shape from \citep{Gatti2021}. The square of $\Sigma_{\text{crit, eff.}}^{-1}$ is also used to reduce the weight of lens-source pairs that are nearby and therefore expected to have poor lensing efficiency \citep{Kwan2017, Lange2022}. 

\item Lens weights:

\begin{equation}
\label{eqn:wsys}
  w_{\text{sys,l}} \equiv
    \begin{cases}
      0 + \frac{\sum\limits_{\substack{\text{spec src} \\ \text{for cluster}}} w_{\rm s} }{\sum\limits_{\substack{\text{phot src} \\ \text{for cluster}}} w_{\rm s}} & \text{, phot src lensing}\\
      1 & \text{, spec src lensing}\\      
    \end{cases}       
\end{equation}
is the lens weight that accounts for lens selection bias introduced by the difference in the source samples used. Here the $0+$ notation indicates that the lens weight for photometric lensing is zero in the case that there are no elements to sum in the numerator of the ratio. This weight is necessary because even with the same underlying lens population, the use of different source samples can introduce a difference in the excess surface density by changing the set of lens-source pairs for a given lens. As a limiting case, a lens with photometric sources but with no spectroscopic sources would, in the absence of this weight, be included in photometric lensing but excluded in spectrotomographic lensing. This lens weight ensures that our analysis compares the same weighted linear combination of lenses. For lensing measurements in this work that consider only a single source bin at a time, the lens weight is calculated independently per source bin; for lensing measurements that consider all source bins at once, a single lens weight is calculated.

In Figure \ref{fig:nz-phot-spec} we illustrate a schematic diagram for spectrotomographic lensing demonstrating the need for systematic lens weights. The filled gray circle outlines the lens (cluster). The different fraction of sources behind a lens in the photometric and spectroscopic source galaxy sample cases leads to a given cluster having different weight in the population average excess surface density. The lens weights account for this, reducing the weight of lenses in the photometric analysis to match the importance of a lens in the spectrotomographic analysis. 

As illustrated in Figure~\ref{fig:nz-phot-spec}, all spectroscopic source galaxies are drawn from the photometric source sample. However, galaxies identified spectroscopically as being in front of or physically associated with the lens (indicated by crosses) can be directly excluded from the spectrotomographic lensing measurement, while they may still contribute to the photometric lensing measurement due to uncertainties in their photometric redshifts.

We emphasize that in order to facilitate a comparison between lensing with the photometric and spectroscopic source samples, the systematic lens weights $w_{\text{sys,l}}$ are always computed using the spectroscopic source sample. In summary, this lens weight enables the use of our excess surface density estimator to test for photometric redshift distribution bias. The lens weights specified in Eqn. \ref{eqn:wsys} are used in all instances of excess surface density measurements with Eqn. \ref{eqn:delta_sigma_estimator}.

\item Boost Factor: The `boost factor' $b$ for the cluster lens-source pairs $ls$ and random-source pairs $rs$,

$$b = \frac{\sum_{\rm ls} w_{\text{sys, l}} w_{\rm s} }{\sum_{\rm rs} w_{\text{sys, r}} w_{\rm s} } $$

accounts for sources physically associated with the lens systems. Such sources have low lensing efficiency but may be assigned non-zero lensing weights in conventional photometric lensing due to photometric redshift uncertainties, thereby diluting the measured lensing signal. The signal must be boosted to correct for this effect, hence the name `boost factor'. We adopt the boost factor estimator defined by \citet{Lange2022} for our photometric lensing measurements. The values of this boost factor correction are shown in Fig. \ref{fig:boost-factor} (Appendix \ref{sec:app_boost}). For spectrotomographic lensing, our requirement that $z_{\rm s} - z_{\rm l} > 0.1$ removes contamination by cluster members of the source galaxy sample. As a result we set $b=1$ for spectrotomographic lensing.

\item Shear response correction:

$$R_{\rm t} = R_{11} \cos^2 (2 \phi) + R_{22} \sin^2(2\phi) + (R_{12} + R_{21}) \sin(2\phi) \cos(2\phi)$$ is the mean projection of the \metacalibration\ response tensor onto the tangential direction of the lens-source pair ($\phi$ is the polar angle of the source in the lens coordinate system).  Here, the \metacalibration\ response tensor used is 

$$\mathbf{R} = \dfrac{\partial \vec{e}}{\partial \gamma} = \left[ 
\begin{bmatrix} R_{11} & R_{12} \\ 
R_{21} & R_{22}
\end{bmatrix} \right] .$$
\end{enumerate}
Our estimator for observed excess surface density $\Delta \Sigma$ divides by the mean tangential \metacalibration{} shear response $\bar{R}_{\rm t}$. 

Together, these correction factors yield an estimator for excess surface density $\Delta \Sigma$ that optimizes sensitivity to galaxies with the most precisely measured shapes and which accounts for differences in the effective weighting of the lens population. By using this estimator, we make a simplifying assumption that any difference in shear response and magnification introduced by the spectroscopic selection function is sufficiently subdominant to photometric redshift effects to enable a proof-of-concept analysis. The combined effect of these correction factors on the estimated excess surface density is shown in Appendix \ref{sec:app_boost} (Fig. \ref{fig:esd-uncalib}).

\subsection{Excess surface density statistical uncertainty quantification}

We quantify statistical uncertainty on excess surface density with jackknife resampling. The jackknife field identification function uses an algorithm combining DBSCAN to identify contiguous regions within the surveys and $k$-means clustering to identify jackknife samples for each contiguous region.

Given these jackknife sample regions, we calculate uncertainty in excess surface density with

\begin{align}
\label{eqn:cov_jk}
C_{ij}^{\mathrm{JK}}\!\left( \Delta\Sigma_{r_1},\, \Delta\Sigma_{r_2} \right)
&= \frac{N_{\mathrm{JK}} - 1}{N_{\mathrm{JK}}}
   \sum_{k=1}^{N_{\mathrm{JK}}}
   \left[
      \left( \Delta\Sigma_{r_1}^{\,k}
        - \overline{\Delta\Sigma_{r_1}} \right)
\right.
\notag\\[4pt]
&\qquad\qquad\qquad\left.
      \times
      \left( \Delta\Sigma_{r_2}^{\,k}
        - \overline{\Delta\Sigma_{r_2}} \right)
   \right],
\end{align}
for realization $k$, radial bins $r_1$, $r_2$, and $N_{\mathrm{JK}}=100$ jackknife regions. 

\subsection{Source redshift distribution uncertainty}

For lensing measurements using source galaxy samples with photometric redshift distributions, we incorporate source redshift uncertainty by Monte Carlo sampling from 100 of the $n(z)$ realizations from \citet{Myles2021}. As a result, systematic uncertainty in the redshift distributions is propagated directly into the excess surface density measurements that rely on photometric redshift distributions. The uncertainty in excess surface density that we can attribute to source $n(z)$ uncertainty can be written:

\begin{align}
\label{eqn:cov_nz}
C_{ij}^{n(z)}\!\left( \Delta\Sigma_{r_1},\, \Delta\Sigma_{r_2} \right)
&= \frac{1}{N_{n(z)}}
   \sum_{k=1}^{N_{n(z)}}
   \left[
      \left( \Delta\Sigma_{r_1}^{\,k}
        - \overline{\Delta\Sigma_{r_1}} \right)
\right.
\notag\\[4pt]
&\qquad\qquad\qquad\left.
      \times
      \left( \Delta\Sigma_{r_2}^{\,k}
        - \overline{\Delta\Sigma_{r_2}} \right)
   \right].
\end{align}

\subsection{Total uncertainty in excess surface density}
\label{sec:covariance}

We note that due to the factor $N_{\mathrm{JK}}$ difference in covariance estimators for jackknife and Monte Carlo sampling, our final uncertainty must be estimated by \textit{separating} the jackknife and $n(z)$ Monte Carlo sampling procedures. Our final covariance on $\Delta \Sigma$ is given by

\begin{equation}
\label{eqn:cov_final}
C_{ij}^{\mathrm{tot}}\!\left( \Delta\Sigma_{r_1},\, 
\Delta\Sigma_{r_2} \right) = C_{ij}^{\mathrm{JK (stat)}} + C_{ij}^{n(z) \mathrm{ (sys)}}.
\end{equation}
We use this estimator for all statistics involving $\Delta \Sigma$, mutatis mutandis. As a result, our estimate for the covariance of the ratio of photometric to spectrotomographic excess surface density measurements is constructed from jackknife and $n(z)$ Monte Carlo realizations.

\subsection{Excess surface density signal-to-noise ratio}

We estimate the total signal-to-noise ratio of each cluster lensing measurement using a standard estimator \citep{Shirasaki2017}:

\begin{equation}
    \label{eqn:SNR}
    \left(\frac{S}{N}\right)^2 = \sum_{\{ r_i, r_j\} } \,\, \langle \Delta\Sigma(r_{p_i}) \rangle \textbf{C}_{ij}^{-1} \langle \Delta\Sigma (r_{p_j}) \rangle
\end{equation}
where $\Delta\Sigma(r_{p_i})$ is the stacked lensing signal for radial bin $i$ and $\textbf{C}$ is the covariance matrix.  

\section{Spectrotomographic weak lensing measurements}
\label{sec:results_lensing}
\begin{figure}[!p]
  \hspace*{-0.2cm}\includegraphics[width=0.96\textwidth]{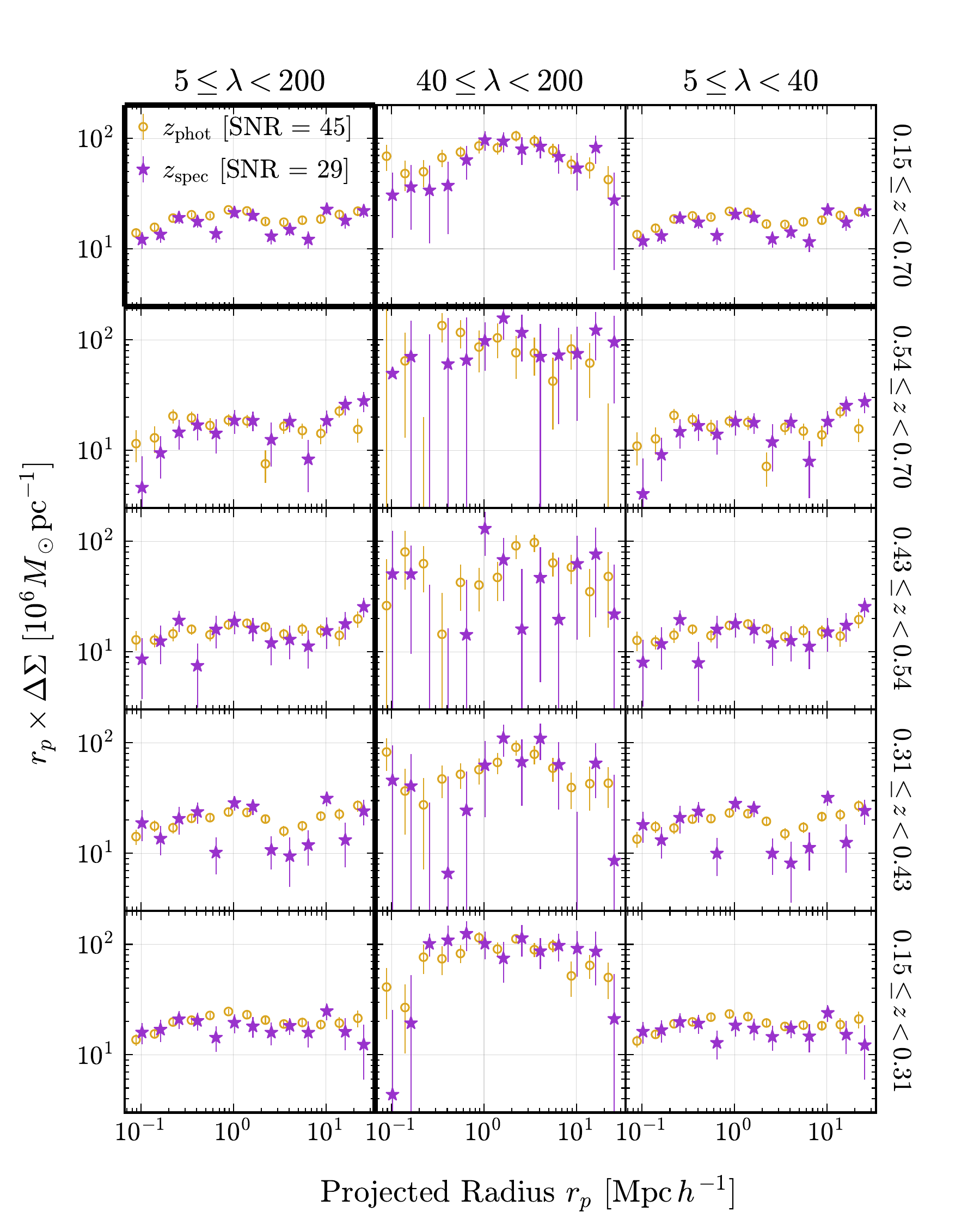}%
  \caption[Excess surface density measurement richness redshift dependence]{Excess surface density measurement for the full dataset and split in bins of cluster richness and redshift. Overall, we find statistical consistency between spectrotomographic (purple stars) and photometric (gold circles) weak lensing. The left column shows clusters for the full richness range, split into four redshift bins. The top row shows clusters for the full redshift range, split into two richness bins. The top left panel contains all clusters in this work with no binning. These cuts of interest are highlighted by bolder figure edges. Spectrotomographic points in this and all $\Delta \Sigma$ figures in this work have an $x$-axis offset for ease of visual comparison.} 
  \label{fig:esd-richness-redshift}
\end{figure}

We detect stacked spectrotomographic weak lensing with a signal-to-noise ratio of 29, compared to 45 for photometric weak lensing (including redshift uncertainty for the latter), as calculated using Eq.~\ref{eqn:SNR}. The top-left panel (outlined in bold) of Figure~\ref{fig:esd-richness-redshift} shows the excess surface density profiles ($\Delta\Sigma$) for the full lens sample, measured using photometric (gold) 
and spectroscopic (purple) source galaxies.  Despite the substantially smaller number density of spectroscopic source galaxies, the uncertainties on the excess surface density are typically only a factor of two larger than those for photometric lensing. We find good agreement between the two measurements, which we investigate further below as a function of lens richness, lens redshift, and source galaxy redshift. 

\subsection{Dependence on lens richness and redshift} 
We investigate the feasibility of spectrotomographic lensing as a function of lens richness and redshift in the remaining panels of Figure~\ref{fig:esd-richness-redshift}. The top row shows the measurements in richness bins over the full lens redshift range, while the left column shows the measurements in redshift bins over the full richness range.

We split the lens sample into two richness bins, $5 \leq \lambda < 40$ and $40 \leq \lambda < 200$. While the 
higher-richness systems exhibit a larger excess surface density amplitude, the statistical significance of the detection is primarily driven by the much more numerous low-richness systems. This suggests that abundant lower-mass lens populations may provide a particularly promising regime for future applications of spectrotomographic lensing.

We further split the lens sample into four redshift bins with edges $[0.15, 0.31, 0.43, 0.54, 0.70]$ to investigate potential redshift-dependent systematic effects. We find good agreement between the photometric and spectrotomographic lensing measurements across the richness and redshift bins. These measurements establish the feasibility of spectrotomographic lensing in bins of richness and redshift, as would be required for calibrating the cluster mass--observable relation.

\subsection{Dependence on source redshift} 
\begin{figure}
  \hspace*{-0.2cm}\includegraphics[width=1\textwidth]{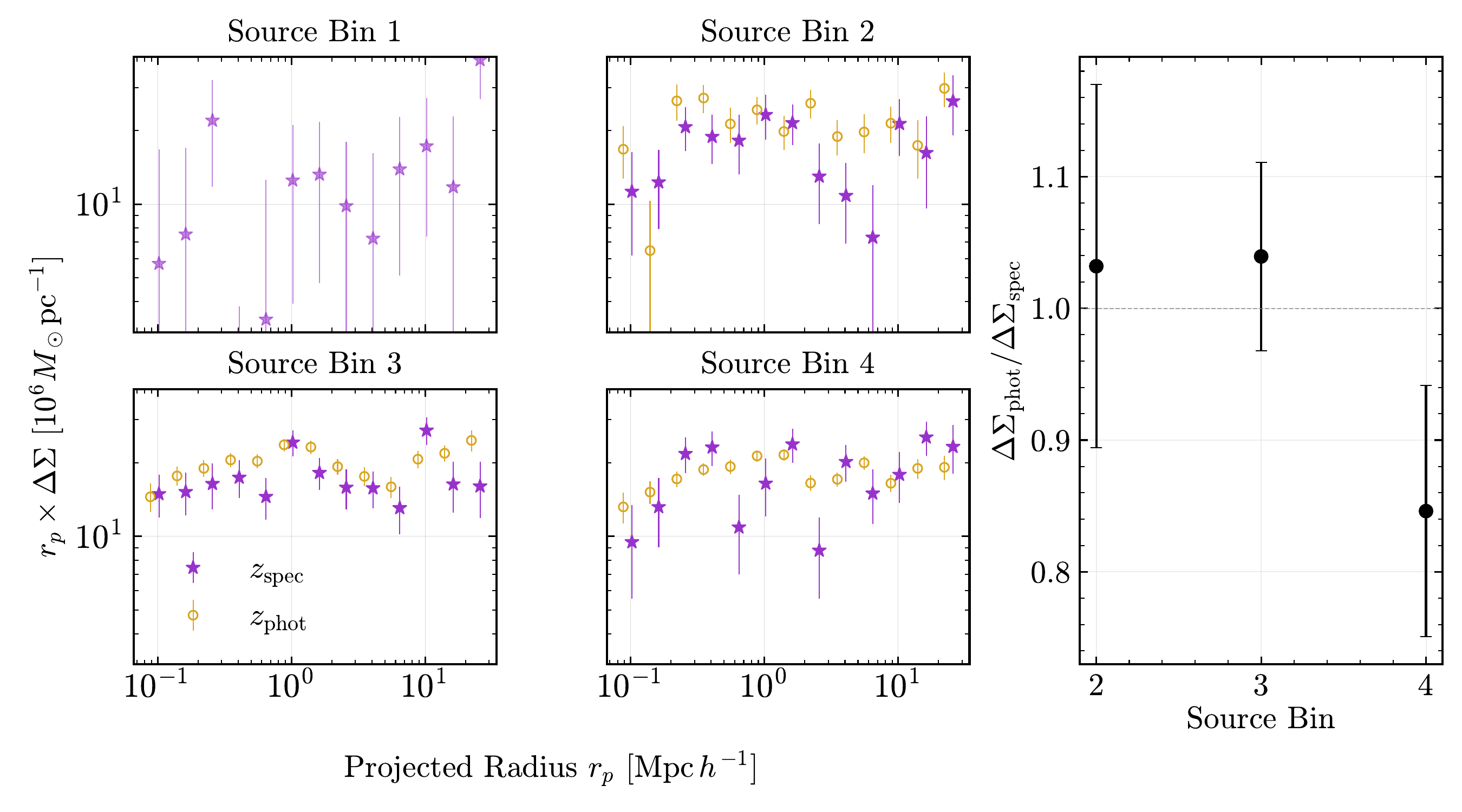}%
  \caption[Excess surface density measurement source redshift dependence]{Excess surface density measurements for photometric (gold circles) and spectrotomographic (purple stars) lensing in bins of source galaxy redshift (left), and the corresponding best-fitting amplitude ratios (right), demonstrating statistical consistency across source bins 2–4. Source bin 1 is excluded from photometric lensing due to its substantial redshift overlap with the lens sample, while spectroscopy enables us to identify individual background galaxies and recover a lensing signal from this population. The comparison provides a test analogous to a shear-ratio test, sensitive to biases in the photometric source redshift distributions and corrections for cluster member contamination, among other systematic effects. Spectrotomographic measurements have an $x$-axis offset for ease of visual comparison.}
  \label{fig:esd-src-redshift-split}
\end{figure}

We investigate the consistency of photometric and spectrotomographic lensing as a function of source redshift using the four DES Y3 tomographic source bins of \citet{Myles2021}. Figure~\ref{fig:esd-src-redshift-split} shows the excess surface density profiles measured using each of these source populations. The lowest-redshift tomographic bin is excluded from our photometric lensing measurements due to its substantial redshift overlap with the lens sample. However, spectroscopy enables us to identify individual source galaxies behind each lens and recover a lensing signal using this source sample. This illustrates an additional advantage of spectrotomographic lensing: the ability to use source galaxies that would otherwise be excluded from photometric lensing analyses.

For source tomographic bins 2--4, the comparison of photometric and spectrotomographic lensing measurements provides a test analogous to a shear-ratio test, sensitive to biases in the photometric source redshift distributions and the correction for cluster member contamination, among other systematic effects. The latter correction can introduce scale-dependent biases. We find statistical consistency between the two measurements in all three tomographic bins. The largest offset is observed for the highest-redshift source bin, although it is not statistically significant given current measurement uncertainties. In this context, note that the average of the ratio shown in Figure~\ref{fig:esd-src-redshift-split}, $\langle \Delta \Sigma_{\rm phot} / \Delta \Sigma_{\rm spec} \rangle$ is not in general equal to the ratio of the averages $\langle \Delta \Sigma_{\rm phot} \rangle / \langle \Delta \Sigma_{\rm spec} \rangle$ that can be inferred from excess surface density curves.

\begin{figure}
  \centering
    \centering
    \includegraphics[width=0.7\textwidth]{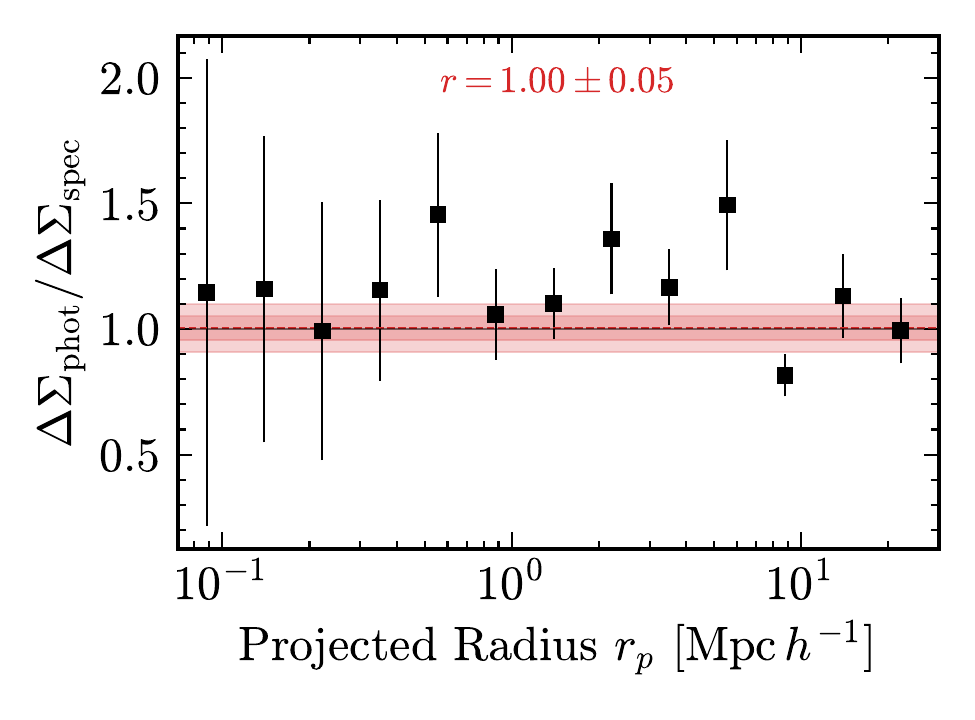}
  \caption[Excess surface density measurement comparison]{Ratio of the excess surface density profiles measured using photometric and spectroscopic source galaxies, combining all lenses and source tomographic bins 2--4. Lens–source pairs are weighted according to Eqn. \ref{eqn:delta_sigma_estimator}. The data points show the mean ratio evaluated across jackknife realizations in each radial bin, with uncertainties given by the square root of the diagonal elements of the total covariance matrix described in \S \ref{sec:covariance}. The red line and shaded bands show the best-fitting constant amplitude ratio and its uncertainty, obtained using the full covariance matrix. With current uncertainties and under the assumptions of our analysis, we find no statistically significant evidence for for a relative calibration bias between photometric and spectrotomographic lensing.
  }
  \label{fig:esd-ratio}
\end{figure}

\subsection{Empirical test of photometric lensing calibration}

Having investigated the consistency of photometric and spectrotomographic lensing as a function of lens and source galaxy properties, we now quantify their overall consistency by fitting a constant amplitude ratio between the excess surface density profiles.

In Figure \ref{fig:esd-ratio} we show the ratio between the excess surface density profile as inferred using the photometric source galaxies and the profile inferred with the subset of these galaxies having spectroscopic redshifts. The red line and bands are a constant-value model fit with weighted least squares using the full covariance, and the ratio is statistically consistent with unity on all scales. The uncertainty interval on each data point is given by the square root of the corresponding diagonal of the covariance matrix from Eqn. \ref{eqn:cov_final}. 
Fitting a constant-value model with weighted least-squares

\begin{equation}
\frac{\Delta \Sigma_{\mathrm{phot}}}{\Delta \Sigma_{\mathrm{spec}}} = \mathbbm{1} r + \epsilon,
\end{equation} 
the ratio parameter minimizing 
\begin{equation}
\left(\frac{\Delta \Sigma_{\mathrm{phot}}}{\Delta \Sigma_{\mathrm{spec}}} - \mathbbm{1} r\right)^{T} \ C^{-1} \ \left(\frac{\Delta \Sigma_{\mathrm{phot}}}{\Delta \Sigma_{\mathrm{spec}}} - \mathbbm{1} r\right),
\end{equation}
where $C$ is given by Eqn. \ref{eqn:cov_final} (replacing $\Delta \Sigma$ with $\Delta \Sigma_{\text{phot}} / \Delta \Sigma_{\text{spec}})$ is 
\begin{equation}
\label{eqn:ratio}
\hat{r}=(\mathbbm{1}^T C^{-1} \mathbbm{1})^{-1} \ \mathbbm{1}^T C^{-1} \frac{\Delta \Sigma_{\mathrm{phot}}}{\Delta \Sigma_{\mathrm{spec}}}
\end{equation}
and has variance 
\begin{equation}
\sigma^2_{\hat{r}} = (\mathbbm{1}^T C^{-1} \mathbbm{1})^{-1}.
\end{equation}
Using Eq.~\ref{eqn:ratio}, we find a best-fitting amplitude ratio of $r = 1.00 \pm 0.05$, consistent with unity. We note that this comparison relies on simplifying assumptions due to the complexities of estimating ratios of noisy measurements \citep{Sun2023}.

Under the assumptions of our analysis, we find no statistically significant evidence for a bias in the calibration of the photometric lensing measurements relative to the spectrotomographic measurements. This comparison provides an empirical test of photometric weak lensing calibration at the 5 percent level, without requiring representative spectroscopy of the photometric source galaxy population. We emphasize that this test is sensitive to the combined impact of systematic effects, rather than isolating biases in the photometric redshift distributions themselves.

\section{Discussion}\label{sec:discussion}

This work demonstrates that existing wide-area spectroscopic surveys provide sufficient source galaxy number densities to measure stacked weak lensing at high statistical significance (SNR $=29$, compared to $45$ for photometric weak lensing). Our analysis represents an initial proof of concept, making use of only a fraction of the imaging and spectroscopic data available for such measurements. These results motivate further development of spectrotomographic lensing both as a means of empirically testing the calibration of photometric weak lensing and as an avenue for calibrating galaxy and cluster masses independently of source photometric redshift uncertainties.

The calibration of source galaxy redshift distributions is one of the leading challenges for extracting cosmological information from Stage IV weak lensing surveys \citep{desc_srd,  Naidoo2023, Robertson2026, Roster2026, Zhen2026}. Considerable effort has therefore been devoted to obtaining spectroscopic samples that enable calibration of the color--redshift relation for these surveys \citep{Masters2015, Masters2017, Masters2019, McCullough2024}. An important advantage of spectrotomographic lensing is that it does not require representative spectroscopy of the photometric source galaxy population. Unlike conventional spectroscopic calibration of photometric redshift distributions, we perform the comparison at the level of the lensing observable itself. Furthermore, the spectroscopic and photometric source samples need not span the same redshift range, provided that differences in the effective weighting of the lens population are accounted for and systematic effects are controlled. While this comparison is sensitive to biases in the photometric source redshift distributions, it also probes other sources of systematic uncertainty, including the correction for cluster member contamination \citep{Varga_2019}.

Spectrotomographic lensing is particularly promising in the context of galaxy cluster cosmology. Uncertainties in source galaxy redshifts and the selection of background galaxies are important contributors to the systematic uncertainty in weak lensing cluster mass calibration \citep{Medezinski2018,McClintock2019, Schrabback2018}. In particular, \citet{Bocquet2024} have shown that source galaxy photometric redshift uncertainty can lead to as much as 10 percent uncertainty in weak lensing mass constraints (representing over 95 percent of the systematic uncertainty budget in weak lensing mass bias at $z_{\mathrm{lens}} \gtrsim 0.5$, see their figure 10). While we defer the inference of cluster masses to future work, our measurements demonstrate the feasibility of spectrotomographic lensing across bins of richness and redshift, as would be required for calibrating cluster mass--observable relations. The statistical power afforded by the more numerous low-richness systems also motivates extending this approach to galaxy-scale halos.

More generally, spectrotomographic lensing represents one extreme in the trade-off between statistical and systematic uncertainty in weak lensing measurements. Similar considerations have motivated color-selected (e.g., blue) galaxy samples to mitigate intrinsic alignments in cosmic shear analyses \citep[e.g.,][]{McCullough2026}, and the construction of source galaxy samples tuned to enable more accurate redshift calibration \citep{DeRose2026}. This may motivate exploring intermediate choices between conventional photometric and exclusively spectroscopic source galaxy samples. The optimal choice will depend on the science application, the statistical power of the resulting measurements, and the extent to which systematic uncertainties can be reduced. Even where such samples do not improve cosmological constraining power, they can provide valuable tests of the robustness of cosmological inference.

As the statistical precision of spectrotomographic lensing measurements improves, further investigation of differing systematic effects between the photometric and spectroscopic source samples will be important. In particular, differences in source galaxy properties and selection, their magnification, and their shear calibration may affect the comparison of the two lensing measurements. Future work could also investigate the use of spectrotomographic lensing to test and improve corrections for cluster member contamination \citep{Varga_2019}. Furthermore, developing a more rigorous statistical framework for quantifying the relative calibration of the two measurements would be valuable, given the complexities of interpreting ratios of uncertain measurements \citep{Sun2023}.

The statistical power of spectrotomographic lensing will depend on both the area of overlap between imaging and spectroscopic surveys and the number density and redshift distribution of spectroscopic source galaxies. In this context, the wide southern-sky coverage of the 4-meter Multi-Object Spectroscopic Telescope (4MOST; \citealt{deJong2019}) and the high density and redshift reach of the Subaru Prime Focus Spectrograph (PFS; \citealt{Takada2014}) are particularly promising. The spectroscopic capabilities of \textit{Euclid} and the Nancy Grace Roman Space Telescope \citep{euclid, RomanROTAC2025} also motivate exploring the potential of spectrotomographic lensing with these datasets. Building on the work of \citet{DellAntonio2020, Sohn2026}, which forecasted the utility of spectrotomographic lensing for individual, massive galaxy clusters, our results motivate consideration of stacked cluster and galaxy lens samples in forecasts of future constraints feasible with spectrotomographic lensing. Increasing the statistical precision of spectrotomographic lensing measurements will enable more stringent empirical tests of weak lensing calibration, particularly valuable in the context of Stage IV cosmological analyses.

\section{Conclusions}\label{sec:conclusion}

We have presented a first detection of stacked spectrotomographic weak lensing using wide-area survey spectroscopy. Combining galaxy shape measurements from DES Y3 with spectroscopic redshifts from DESI DR2 for approximately 1.5 million source galaxies, we measure the excess surface density around approximately 44,600 optically selected galaxy clusters and groups with a signal-to-noise ratio of 29, compared to 45 for conventional photometric weak lensing. Our main findings are as follows:
\begin{itemize}
    \item We demonstrate the feasibility of spectrotomographic lensing across bins of lens richness and redshift, with the statistical significance of the detection primarily driven by the more numerous low-richness systems. Spectroscopy also enables lensing measurements using source galaxies that would otherwise be excluded from photometric weak lensing analyses.

    \item We find consistency between the photometric and spectrotomographic excess surface density measurements across bins of lens richness, lens redshift, and source redshift. Under the assumptions of our analysis, we measure a relative amplitude of $r = 1.00 \pm 0.05$, demonstrating the utility of spectrotomographic lensing as an empirical test of photometric weak lensing calibration without requiring representative spectroscopy of the photometric source galaxy population.
\end{itemize}

While spectrotomographic lensing comes at the cost of increased statistical uncertainty relative to its photometric counterpart, our analysis makes use of only a fraction of the data available for such measurements. The overlap of DESI with other weak lensing datasets, including HSC and KiDS, offers opportunities to improve upon the statistical precision achieved in this initial proof of concept. The combination of imaging data from the Vera C. Rubin Observatory LSST, \textit{Euclid}, and the Nancy Grace Roman Space Telescope with spectroscopy from surveys such as DESI, 4MOST, and PFS opens up further opportunities for spectrotomographic lensing. As the statistical power of weak lensing measurements increases, so too will the requirements on the calibration of systematic uncertainties 
\citep{desc_srd, euclid, RomanROTAC2025}. 
In an era of precision cosmology enabled by wide-area imaging and spectroscopic galaxy surveys, our results motivate further exploration of spectrotomographic lensing both as a means of calibrating galaxy and cluster masses independently of source photometric redshift uncertainties and as an empirical test of the robustness of conventional photometric weak lensing measurements.

\section*{Data availability}
The DESI Data Release 2 spectroscopic catalog will be released on a timeline determined by DESI policy. The data points of the figures in this work are available at the following link \url{https://github.com/darynaYus/spectrotomographic-lensing-paper}.

\section*{Acknowledgments}

We thank Steve Allen, Adam Mantz, Peter Melchior, Eduardo Rozo, and Michael Strauss for helpful discussions.

Support for this work was provided by The Brinson Foundation through a Brinson Prize Fellowship grant.

E.B. and M.K. acknowledge financial support from the European Research Council (ERC) Consolidator Grant under the European Union’s Horizon 2020 research and innovation program (grant agreement CoG DarkQuest No 101002585). 

This research was supported by the Munich Institute for Astro-, Particle and BioPhysics (MIAPbP) which is funded by the Deutsche Forschungsgemeinschaft (DFG, German Research Foundation) under Germany´s Excellence Strategy – EXC-2094/2 – 390783311.

This project used public archival data from the Dark Energy Survey (DES). Funding for the DES Projects has been provided by the U.S. Department of Energy, the U.S. National Science Foundation, the Ministry of Science and Education of Spain, the Science and Technology Facilities Council of the United Kingdom, the Higher Education Funding Council for England, the National Center for Supercomputing Applications at the University of Illinois at Urbana–Champaign, the Kavli Institute of Cosmological Physics at the University of Chicago, the Center for Cosmology and Astro-Particle Physics at the Ohio State University, the Mitchell Institute for Fundamental Physics and Astronomy at Texas A\&M University, Financiadora de Estudos e Projetos, Fundação Carlos Chagas Filho de Amparo à Pesquisa do Estado do Rio de Janeiro, Conselho Nacional de Desenvolvimento Científico e Tecnológico and the Ministério da Ciência, Tecnologia e Inovação, the Deutsche Forschungsgemeinschaft and the Collaborating Institutions in the Dark Energy Survey.

The Collaborating Institutions are Argonne National Laboratory, the University of California at Santa Cruz, the University of Cambridge, Centro de Investigaciones Enérgeticas, Medioambientales y Tecnológicas–Madrid, the University of Chicago, University College London, the DES-Brazil Consortium, the University of Edinburgh, the Eidgenössische Technische Hochschule (ETH) Zürich, Fermi National Accelerator Laboratory, the University of Illinois at Urbana-Champaign, the Institut de Ciències de l’Espai (IEEC/CSIC), the Institut de Física d’Altes Energies, Lawrence Berkeley National Laboratory, the Ludwig-Maximilians Universität München and the associated Excellence Cluster Universe, the University of Michigan, the National Optical Astronomy Observatory, the University of Nottingham, The Ohio State University, the OzDES Membership Consortium, the University of Pennsylvania, the University of Portsmouth, SLAC National Accelerator Laboratory, Stanford University, the University of Sussex, and Texas A\&M University.

Based in part on observations at Cerro Tololo Inter-American Observatory, National Optical Astronomy Observatory, which is operated by the Association of Universities for Research in Astronomy (AURA) under a cooperative agreement with the National Science Foundation.

This research used data obtained with the Dark Energy Spectroscopic Instrument (DESI). DESI construction and operations is managed by the Lawrence Berkeley National Laboratory. This material is based upon work supported by the U.S. Department of Energy, Office of Science, Office of High-Energy Physics, under Contract No. DE–AC02–05CH11231, and by the National Energy Research Scientific Computing Center, a DOE Office of Science User Facility under the same contract. Additional support for DESI was provided by the U.S. National Science Foundation (NSF), Division of Astronomical Sciences under Contract No. AST-0950945 to the NSF’s National Optical-Infrared Astronomy Research Laboratory; the Science and Technology Facilities Council of the United Kingdom; the Gordon and Betty Moore Foundation; the Heising-Simons Foundation; the French Alternative Energies and Atomic Energy Commission (CEA); the National Council of Humanities, Science and Technology of Mexico (CONAHCYT); the Ministry of Science and Innovation of Spain (MICINN), and by the DESI Member Institutions: www.desi.lbl.gov/collaborating-institutions. The DESI collaboration is honored to be permitted to conduct scientific research on I’oligam Du’ag (Kitt Peak), a mountain with particular significance to the Tohono O’odham Nation. Any opinions, findings, and conclusions or recommendations expressed in this material are those of the author(s) and do not necessarily reflect the views of the U.S. National Science Foundation, the U.S. Department of Energy, or any of the listed funding agencies.

This work made use of software cited as follows: \citet{numpy, scipy, emcee, pandas, Lange2022, astropy:2013, astropy:2018, astropy:2022}

\bibliographystyle{unsrtnat-etal}
\bibliography{main, desi, oss}

@ARTICLE{FiberSystem.Poppett.2024,
       author = {{Poppett}, Claire and {Tyas}, Luke and {Aguilar}, J. and {Bebek}, Christopher and {Bramall}, D. and {Claybaugh}, T. and {Edelstein}, J. and {Fagrelius}, P. and {Heetderks}, H. and {Jelinsky}, P. and {Jelinsky}, S. and {Lafever}, Robin and {Lambert}, A. and {Lampton}, M. and {Levi}, Michael E. and {Martini}, P. and {Rockosi}, C. and {Schmoll}, J. and {Sharples}, Ray M. and {Sirk}, Martin and {Wishnow}, Edward and {Yu}, Jiaxi and {Ahlen}, S. and {Bault}, A. and {BenZvi}, S. and {Brooks}, D. and {Cole}, S. and {de la Macorra}, A. and {Dey}, Arjun and {Doel}, P. and {Fanning}, K. and {Font-Ribera}, A. and {Forero-Romero}, J.~E. and {Gazta{\~n}aga}, E. and {Gontcho A Gontcho}, S. and {Gonzalez-Morales}, A.~X. and {Hahn}, C. and {Honscheid}, K. and {Jimenez}, J. and {Juneau}, S. and {Kirkby}, D. and {Kremin}, A. and {Landriau}, M. and {Le Guillou}, L. and {Manera}, M. and {Meisner}, A. and {Miquel}, R. and {Moustakas}, J. and {Mueller}, E. and {Mu{\~n}oz-Guti{\'e}rrez}, A. and {Myers}, A.~D. and {Nie}, J. and {Niz}, G. and {Palanque-Delabrouille}, N. and {Percival}, W.~J. and {Prada}, F. and {Rabinowitz}, D. and {Rezaie}, M. and {Rossi}, G. and {Sanchez}, E. and {Schlafly}, Edward F. and {Schlegel}, D. and {Schubnell}, M. and {Seo}, H. and {Sprayberry}, D. and {Tarl{\'e}}, G. and {Vargas-Maga{\~n}a}, M. and {Weaver}, B.~A. and {Zhou}, R.},
        title = "{Overview of the Fiber System for the Dark Energy Spectroscopic Instrument}",
      journal = {\aj},
         year = 2024,
        month = dec,
       volume = {168},
       number = {6},
          eid = {245},
        pages = {245},
          doi = {10.3847/1538-3881/ad76a4},
       adsurl = {https://ui.adsabs.harvard.edu/abs/2024AJ....168..245P}
}

@ARTICLE{DESI2016a.Science,
       author = {{DESI Collaboration} and {Aghamousa}, Amir and {Aguilar}, Jessica and {Ahlen}, Steve and {Alam}, Shadab and {Allen}, Lori E. and {Allende Prieto}, Carlos and {Annis}, James and {Bailey}, Stephen and {Balland}, Christophe and {Ballester}, Otger and {Baltay}, Charles and {Beaufore}, Lucas and {Bebek}, Chris and {Beers}, Timothy C. and {Bell}, Eric F. and {Bernal}, Jos{\'e} Luis and {Besuner}, Robert and {Beutler}, Florian and {Blake}, Chris and {Bleuler}, Hannes and {Blomqvist}, Michael and {Blum}, Robert and {Bolton}, Adam S. and {Briceno}, Cesar and {Brooks}, David and {Brownstein}, Joel R. and {Buckley-Geer}, Elizabeth and {Burden}, Angela and {Burtin}, Etienne and {Busca}, Nicolas G. and {Cahn}, Robert N. and {Cai}, Yan-Chuan and {Cardiel-Sas}, Laia and {Carlberg}, Raymond G. and {Carton}, Pierre-Henri and {Casas}, Ricard and {Castander}, Francisco J. and {Cervantes-Cota}, Jorge L. and {Claybaugh}, Todd M. and {Close}, Madeline and {Coker}, Carl T. and {Cole}, Shaun and {Comparat}, Johan and {Cooper}, Andrew P. and {Cousinou}, M. -C. and {Crocce}, Martin and {Cuby}, Jean-Gabriel and {Cunningham}, Daniel P. and {Davis}, Tamara M. and {Dawson}, Kyle S. and {de la Macorra}, Axel and {De Vicente}, Juan and {Delubac}, Timoth{\'e}e and {Derwent}, Mark and {Dey}, Arjun and {Dhungana}, Govinda and {Ding}, Zhejie and {Doel}, Peter and {Duan}, Yutong T. and {Ealet}, Anne and {Edelstein}, Jerry and {Eftekharzadeh}, Sarah and {Eisenstein}, Daniel J. and {Elliott}, Ann and {Escoffier}, St{\'e}phanie and {Evatt}, Matthew and {Fagrelius}, Parker and {Fan}, Xiaohui and {Fanning}, Kevin and {Farahi}, Arya and {Farihi}, Jay and {Favole}, Ginevra and {Feng}, Yu and {Fernandez}, Enrique and {Findlay}, Joseph R. and {Finkbeiner}, Douglas P. and {Fitzpatrick}, Michael J. and {Flaugher}, Brenna and {Flender}, Samuel and {Font-Ribera}, Andreu and {Forero-Romero}, Jaime E. and {Fosalba}, Pablo and {Frenk}, Carlos S. and {Fumagalli}, Michele and {Gaensicke}, Boris T. and {Gallo}, Giuseppe and {Garcia-Bellido}, Juan and {Gaztanaga}, Enrique and {Pietro Gentile Fusillo}, Nicola and {Gerard}, Terry and {Gershkovich}, Irena and {Giannantonio}, Tommaso and {Gillet}, Denis and {Gonzalez-de-Rivera}, Guillermo and {Gonzalez-Perez}, Violeta and {Gott}, Shelby and {Graur}, Or and {Gutierrez}, Gaston and {Guy}, Julien and {Habib}, Salman and {Heetderks}, Henry and {Heetderks}, Ian and {Heitmann}, Katrin and {Hellwing}, Wojciech A. and {Herrera}, David A. and {Ho}, Shirley and {Holland}, Stephen and {Honscheid}, Klaus and {Huff}, Eric and {Hutchinson}, Timothy A. and {Huterer}, Dragan and {Hwang}, Ho Seong and {Illa Laguna}, Joseph Maria and {Ishikawa}, Yuzo and {Jacobs}, Dianna and {Jeffrey}, Niall and {Jelinsky}, Patrick and {Jennings}, Elise and {Jiang}, Linhua and {Jimenez}, Jorge and {Johnson}, Jennifer and {Joyce}, Richard and {Jullo}, Eric and {Juneau}, St{\'e}phanie and {Kama}, Sami and {Karcher}, Armin and {Karkar}, Sonia and {Kehoe}, Robert and {Kennamer}, Noble and {Kent}, Stephen and {Kilbinger}, Martin and {Kim}, Alex G. and {Kirkby}, David and {Kisner}, Theodore and {Kitanidis}, Ellie and {Kneib}, Jean-Paul and {Koposov}, Sergey and {Kovacs}, Eve and {Koyama}, Kazuya and {Kremin}, Anthony and {Kron}, Richard and {Kronig}, Luzius and {Kueter-Young}, Andrea and {Lacey}, Cedric G. and {Lafever}, Robin and {Lahav}, Ofer and {Lambert}, Andrew and {Lampton}, Michael and {Landriau}, Martin and {Lang}, Dustin and {Lauer}, Tod R. and {Le Goff}, Jean-Marc and {Le Guillou}, Laurent and {Le Van Suu}, Auguste and {Lee}, Jae Hyeon and {Lee}, Su-Jeong and {Leitner}, Daniela and {Lesser}, Michael and {Levi}, Michael E. and {L'Huillier}, Benjamin and {Li}, Baojiu and {Liang}, Ming and {Lin}, Huan and {Linder}, Eric and {Loebman}, Sarah R. and {Luki{\'c}}, Zarija and {Ma}, Jun and {MacCrann}, Niall and {Magneville}, Christophe and {Makarem}, Laleh and {Manera}, Marc and {Manser}, Christopher J. and {Marshall}, Robert and {Martini}, Paul and {Massey}, Richard and {Matheson}, Thomas and {McCauley}, Jeremy and {McDonald}, Patrick and {McGreer}, Ian D. and {Meisner}, Aaron and {Metcalfe}, Nigel and {Miller}, Timothy N. and {Miquel}, Ramon and {Moustakas}, John and {Myers}, Adam and {Naik}, Milind and {Newman}, Jeffrey A. and {Nichol}, Robert C. and {Nicola}, Andrina and {Nicolati da Costa}, Luiz and {Nie}, Jundan and {Niz}, Gustavo and {Norberg}, Peder and {Nord}, Brian and {Norman}, Dara and {Nugent}, Peter and {O'Brien}, Thomas and {Oh}, Minji and {Olsen}, Knut A.~G. and {Padilla}, Cristobal and {Padmanabhan}, Hamsa and {Padmanabhan}, Nikhil and {Palanque-Delabrouille}, Nathalie and {Palmese}, Antonella and {Pappalardo}, Daniel and {P{\^a}ris}, Isabelle and {Park}, Changbom and {Patej}, Anna and {Peacock}, John A. and {Peiris}, Hiranya V. and {Peng}, Xiyan and {Percival}, Will J. and {Perruchot}, Sandrine and {Pieri}, Matthew M. and {Pogge}, Richard and {Pollack}, Jennifer E. and {Poppett}, Claire and {Prada}, Francisco and {Prakash}, Abhishek and {Probst}, Ronald G. and {Rabinowitz}, David and {Raichoor}, Anand and {Ree}, Chang Hee and {Refregier}, Alexandre and {Regal}, Xavier and {Reid}, Beth and {Reil}, Kevin and {Rezaie}, Mehdi and {Rockosi}, Constance M. and {Roe}, Natalie and {Ronayette}, Samuel and {Roodman}, Aaron and {Ross}, Ashley J. and {Ross}, Nicholas P. and {Rossi}, Graziano and {Rozo}, Eduardo and {Ruhlmann-Kleider}, Vanina and {Rykoff}, Eli S. and {Sabiu}, Cristiano and {Samushia}, Lado and {Sanchez}, Eusebio and {Sanchez}, Javier and {Schlegel}, David J. and {Schneider}, Michael and {Schubnell}, Michael and {Secroun}, Aur{\'e}lia and {Seljak}, Uros and {Seo}, Hee-Jong and {Serrano}, Santiago and {Shafieloo}, Arman and {Shan}, Huanyuan and {Sharples}, Ray and {Sholl}, Michael J. and {Shourt}, William V. and {Silber}, Joseph H. and {Silva}, David R. and {Sirk}, Martin M. and {Slosar}, Anze and {Smith}, Alex and {Smoot}, George F. and {Som}, Debopam and {Song}, Yong-Seon and {Sprayberry}, David and {Staten}, Ryan and {Stefanik}, Andy and {Tarle}, Gregory and {Sien Tie}, Suk and {Tinker}, Jeremy L. and {Tojeiro}, Rita and {Valdes}, Francisco and {Valenzuela}, Octavio and {Valluri}, Monica and {Vargas-Magana}, Mariana and {Verde}, Licia and {Walker}, Alistair R. and {Wang}, Jiali and {Wang}, Yuting and {Weaver}, Benjamin A. and {Weaverdyck}, Curtis and {Wechsler}, Risa H. and {Weinberg}, David H. and {White}, Martin and {Yang}, Qian and {Yeche}, Christophe and {Zhang}, Tianmeng and {Zhao}, Gong-Bo and {Zheng}, Yi and {Zhou}, Xu and {Zhou}, Zhimin and {Zhu}, Yaling and {Zou}, Hu and {Zu}, Ying},
        title = "{The DESI Experiment Part I: Science,Targeting, and Survey Design}",
      journal = {arXiv e-prints},
         year = 2016,
        month = oct,
          eid = {arXiv:1611.00036},
        pages = {arXiv:1611.00036},
archivePrefix = {arXiv},
       eprint = {1611.00036},
 primaryClass = {astro-ph.IM},
       adsurl = {https://ui.adsabs.harvard.edu/abs/2016arXiv161100036D}
}

@ARTICLE{DESI2023b.KP1.EDR,
       author = {{DESI Collaboration} and {Adame}, A.~G. and {Aguilar}, J. and {Ahlen}, S. and {Alam}, S. and {Aldering}, G. and {Alexander}, D.~M. and {Alfarsy}, R. and {Allende Prieto}, C. and {Alvarez}, M. and {Alves}, O. and {Anand}, A. and {Andrade-Oliveira}, F. and {Armengaud}, E. and {Asorey}, J. and {Avila}, S. and {Aviles}, A. and {Bailey}, S. and {Balaguera-Antol{\'\i}nez}, A. and {Ballester}, O. and {Baltay}, C. and {Bault}, A. and {Bautista}, J. and {Behera}, J. and {Beltran}, S.~F. and {BenZvi}, S. and {Beraldo e Silva}, L. and {Bermejo-Climent}, J.~R. and {Berti}, A. and {Besuner}, R. and {Beutler}, F. and {Bianchi}, D. and {Blake}, C. and {Blum}, R. and {Bolton}, A.~S. and {Brieden}, S. and {Brodzeller}, A. and {Brooks}, D. and {Brown}, Z. and {Buckley-Geer}, E. and {Burtin}, E. and {Cabayol-Garcia}, L. and {Cai}, Z. and {Canning}, R. and {Cardiel-Sas}, L. and {Carnero Rosell}, A. and {Castander}, F.~J. and {Cervantes-Cota}, J.~L. and {Chabanier}, S. and {Chaussidon}, E. and {Chaves-Montero}, J. and {Chen}, S. and {Chen}, X. and {Chuang}, C. and {Claybaugh}, T. and {Cole}, S. and {Cooper}, A.~P. and {Cuceu}, A. and {Davis}, T.~M. and {Dawson}, K. and {de Belsunce}, R. and {de la Cruz}, R. and {de la Macorra}, A. and {Della Costa}, J. and {de Mattia}, A. and {Demina}, R. and {Demirbozan}, U. and {DeRose}, J. and {Dey}, A. and {Dey}, B. and {Dhungana}, G. and {Ding}, J. and {Ding}, Z. and {Doel}, P. and {Doshi}, R. and {Douglass}, K. and {Edge}, A. and {Eftekharzadeh}, S. and {Eisenstein}, D.~J. and {Elliott}, A. and {Ereza}, J. and {Escoffier}, S. and {Fagrelius}, P. and {Fan}, X. and {Fanning}, K. and {Fawcett}, V.~A. and {Ferraro}, S. and {Flaugher}, B. and {Font-Ribera}, A. and {Forero-Romero}, J.~E. and {Forero-S{\'a}nchez}, D. and {Frenk}, C.~S. and {G{\"a}nsicke}, B.~T. and {Garc{\'\i}a}, L. {\'A}. and {Garc{\'\i}a-Bellido}, J. and {Garcia-Quintero}, C. and {Garrison}, L.~H. and {Gil-Mar{\'\i}n}, H. and {Golden-Marx}, J. and {Gontcho A Gontcho}, S. and {Gonzalez-Morales}, A.~X. and {Gonzalez-Perez}, V. and {Gordon}, C. and {Graur}, O. and {Green}, D. and {Gruen}, D. and {Guy}, J. and {Hadzhiyska}, B. and {Hahn}, C. and {Han}, J.~J. and {Hanif}, M.~M.~S. and {Herrera-Alcantar}, H.~K. and {Honscheid}, K. and {Hou}, J. and {Howlett}, C. and {Huterer}, D. and {Ir{\v{s}}i{\v{c}}}, V. and {Ishak}, M. and {Jacques}, A. and {Jana}, A. and {Jiang}, L. and {Jimenez}, J. and {Jing}, Y.~P. and {Joudaki}, S. and {Joyce}, R. and {Jullo}, E. and {Juneau}, S. and {Kara{\c{c}}ayl{\i}}, N.~G. and {Karim}, T. and {Kehoe}, R. and {Kent}, S. and {Khederlarian}, A. and {Kim}, S. and {Kirkby}, D. and {Kisner}, T. and {Kitaura}, F. and {Kizhuprakkat}, N. and {Kneib}, J. and {Koposov}, S.~E. and {Kov{\'a}cs}, A. and {Kremin}, A. and {Krolewski}, A. and {L'Huillier}, B. and {Lahav}, O. and {Lambert}, A. and {Lamman}, C. and {Lan}, T. -W. and {Landriau}, M. and {Lang}, D. and {Lange}, J.~U. and {Lasker}, J. and {Leauthaud}, A. and {Le Guillou}, L. and {Levi}, M.~E. and {Li}, T.~S. and {Linder}, E. and {Lyons}, A. and {Magneville}, C. and {Manera}, M. and {Manser}, C.~J. and {Margala}, D. and {Martini}, P. and {McDonald}, P. and {Medina}, G.~E. and {Medina-Varela}, L. and {Meisner}, A. and {Mena-Fern{\'a}ndez}, J. and {Meneses-Rizo}, J. and {Mezcua}, M. and {Miquel}, R. and {Montero-Camacho}, P. and {Moon}, J. and {Moore}, S. and {Moustakas}, J. and {Mueller}, E. and {Mundet}, J. and {Mu{\~n}oz-Guti{\'e}rrez}, A. and {Myers}, A.~D. and {Nadathur}, S. and {Napolitano}, L. and {Neveux}, R. and {Newman}, J.~A. and {Nie}, J. and {Nikutta}, R. and {Niz}, G. and {Norberg}, P. and {Noriega}, H.~E. and {Paillas}, E. and {Palanque-Delabrouille}, N. and {Palmese}, A. and {Pan}, Z. and {Parkinson}, D. and {Penmetsa}, S. and {Percival}, W.~J. and {P{\'e}rez-Fern{\'a}ndez}, A. and {P{\'e}rez-R{\`a}fols}, I. and {Pieri}, M. and {Poppett}, C. and {Porredon}, A. and {Pothier}, S. and {Prada}, F. and {Pucha}, R. and {Raichoor}, A. and {Ram{\'\i}rez-P{\'e}rez}, C. and {Ramirez-Solano}, S. and {Rashkovetskyi}, M. and {Ravoux}, C. and {Rocher}, A. and {Rockosi}, C. and {Ross}, A.~J. and {Rossi}, G. and {Ruggeri}, R. and {Ruhlmann-Kleider}, V. and {Sabiu}, C.~G. and {Said}, K. and {Saintonge}, A. and {Samushia}, L. and {Sanchez}, E. and {Saulder}, C. and {Schaan}, E. and {Schlafly}, E.~F. and {Schlegel}, D. and {Scholte}, D. and {Schubnell}, M. and {Seo}, H. and {Shafieloo}, A. and {Sharples}, R. and {Sheu}, W. and {Silber}, J. and {Sinigaglia}, F. and {Siudek}, M. and {Slepian}, Z. and {Smith}, A. and {Soumagnac}, M.~T. and {Sprayberry}, D. and {Stephey}, L. and {Su{\'a}rez-P{\'e}rez}, J. and {Sun}, Z. and {Tan}, T. and {Tarl{\'e}}, G. and {Tojeiro}, R. and {Ure{\~n}a-L{\'o}pez}, L.~A. and {Vaisakh}, R. and {Valcin}, D. and {Valdes}, F. and {Valluri}, M. and {Vargas-Maga{\~n}a}, M. and {Variu}, A. and {Verde}, L. and {Walther}, M. and {Wang}, B. and {Wang}, M.~S. and {Weaver}, B.~A. and {Weaverdyck}, N. and {Wechsler}, R.~H. and {White}, M. and {Xie}, Y. and {Yang}, J. and {Y{\`e}che}, C. and {Yu}, J. and {Yuan}, S. and {Zhang}, H. and {Zhang}, Z. and {Zhao}, C. and {Zheng}, Z. and {Zhou}, R. and {Zhou}, Z. and {Zou}, H. and {Zou}, S. and {Zu}, Y.},
        title = "{The Early Data Release of the Dark Energy Spectroscopic Instrument}",
      journal = {\aj},
         year = 2024,
        month = aug,
       volume = {168},
       number = {2},
          eid = {58},
        pages = {58},
          doi = {10.3847/1538-3881/ad3217},
archivePrefix = {arXiv},
       eprint = {2306.06308},
 primaryClass = {astro-ph.CO},
       adsurl = {https://ui.adsabs.harvard.edu/abs/2024AJ....168...58D}
}

@ARTICLE{Spectro.Pipeline.Guy.2023,
       author = {{Guy}, J. and {Bailey}, S. and {Kremin}, A. and {Alam}, Shadab and {Alexander}, D.~M. and {Allende Prieto}, C. and {BenZvi}, S. and {Bolton}, A.~S. and {Brooks}, D. and {Chaussidon}, E. and {Cooper}, A.~P. and {Dawson}, K. and {de la Macorra}, A. and {Dey}, A. and {Dey}, Biprateep and {Dhungana}, G. and {Eisenstein}, D.~J. and {Font-Ribera}, A. and {Forero-Romero}, J.~E. and {Gazta{\~n}aga}, E. and {Gontcho A Gontcho}, S. and {Green}, D. and {Honscheid}, K. and {Ishak}, M. and {Kehoe}, R. and {Kirkby}, D. and {Kisner}, T. and {Koposov}, Sergey E. and {Lan}, Ting-Wen and {Landriau}, M. and {Le Guillou}, L. and {Levi}, Michael E. and {Magneville}, C. and {Manser}, Christopher J. and {Martini}, P. and {Meisner}, Aaron M. and {Miquel}, R. and {Moustakas}, J. and {Myers}, Adam D. and {Newman}, Jeffrey A. and {Nie}, Jundan and {Palanque-Delabrouille}, N. and {Percival}, W.~J. and {Poppett}, C. and {Prada}, F. and {Raichoor}, A. and {Ravoux}, C. and {Ross}, A.~J. and {Schlafly}, E.~F. and {Schlegel}, D. and {Schubnell}, M. and {Sharples}, Ray M. and {Tarl{\'e}}, Gregory and {Weaver}, B.~A. and {Y{\'e}che}, Christophe and {Zhou}, Rongpu and {Zhou}, Zhimin and {Zou}, H.},
        title = "{The Spectroscopic Data Processing Pipeline for the Dark Energy Spectroscopic Instrument}",
      journal = {\aj},
         year = 2023,
        month = apr,
       volume = {165},
       number = {4},
          eid = {144},
        pages = {144},
          doi = {10.3847/1538-3881/acb212},
archivePrefix = {arXiv},
       eprint = {2209.14482},
 primaryClass = {astro-ph.IM},
       adsurl = {https://ui.adsabs.harvard.edu/abs/2023AJ....165..144G}
}

@ARTICLE{Corrector.Miller.2023,
       author = {{Miller}, Timothy N. and {Doel}, Peter and {Gutierrez}, Gaston and {Besuner}, Robert and {Brooks}, David and {Gallo}, Giuseppe and {Heetderks}, Henry and {Jelinsky}, Patrick and {Kent}, Stephen M. and {Lampton}, Michael and {Levi}, Michael E. and {Liang}, Ming and {Meisner}, Aaron and {Sholl}, Michael J. and {Silber}, Joseph Harry and {Sprayberry}, David and {Aguilar}, Jessica Nicole and {de la Macorra}, Axel and {Eisenstein}, Daniel and {Fanning}, Kevin and {Font-Ribera}, Andreu and {Gazta{\~n}aga}, Enrique and {Gontcho A Gontcho}, Satya and {Honscheid}, Klaus and {Jimenez}, Jorge and {Joyce}, Dick and {Kehoe}, Robert and {Kisner}, Theodore and {Kremin}, Anthony and {Landriau}, Martin and {Le Guillou}, Laurent and {Magneville}, Christophe and {Martini}, Paul and {Miquel}, Ramon and {Moustakas}, John and {Nie}, Jundan and {Percival}, Will and {Poppett}, Claire and {Prada}, Francisco and {Rossi}, Graziano and {Schlegel}, David and {Schubnell}, Michael and {Seo}, Hee-Jong and {Sharples}, Ray and {Tarl{\'e}}, Gregory and {Vargas-Maga{\~n}a}, Mariana and {Zhou}, Zhimin and {the DESI Collaboration}},
        title = "{The Optical Corrector for the Dark Energy Spectroscopic Instrument}",
      journal = {\aj},
         year = 2024,
        month = aug,
       volume = {168},
       number = {2},
          eid = {95},
        pages = {95},
          doi = {10.3847/1538-3881/ad45fe},
archivePrefix = {arXiv},
       eprint = {2306.06310},
 primaryClass = {astro-ph.IM},
       adsurl = {https://ui.adsabs.harvard.edu/abs/2024AJ....168...95M}
}

@ARTICLE{FocalPlane.Silber.2023,
       author = {{Silber}, Joseph Harry and {Fagrelius}, Parker and {Fanning}, Kevin and {Schubnell}, Michael and {Aguilar}, Jessica Nicole and {Ahlen}, Steven and {Ameel}, Jon and {Ballester}, Otger and {Baltay}, Charles and {Bebek}, Chris and {Benton Beard}, Dominic and {Besuner}, Robert and {Cardiel-Sas}, Laia and {Casas}, Ricard and {Castander}, Francisco Javier and {Claybaugh}, Todd and {Dobson}, Carl and {Duan}, Yutong and {Dunlop}, Patrick and {Edelstein}, Jerry and {Emmet}, William T. and {Elliott}, Ann and {Evatt}, Matthew and {Gershkovich}, Irena and {Guy}, Julien and {Harris}, Stu and {Heetderks}, Henry and {Heetderks}, Ian and {Honscheid}, Klaus and {Illa}, Jose Maria and {Jelinsky}, Patrick and {Jelinsky}, Sharon R. and {Jimenez}, Jorge and {Karcher}, Armin and {Kent}, Stephen and {Kirkby}, David and {Kneib}, Jean-Paul and {Lambert}, Andrew and {Lampton}, Mike and {Leitner}, Daniela and {Levi}, Michael and {McCauley}, Jeremy and {Meisner}, Aaron and {Miller}, Timothy N. and {Miquel}, Ramon and {Mundet}, Juli{\'a} and {Poppett}, Claire and {Rabinowitz}, David and {Reil}, Kevin and {Roman}, David and {Schlegel}, David and {Serrano}, Santiago and {Van Shourt}, William and {Sprayberry}, David and {Tarl{\'e}}, Gregory and {Tie}, Suk Sien and {Weaverdyck}, Curtis and {Zhang}, Kai and {Azzaro}, Marco and {Bailey}, Stephen and {Becerril}, Santiago and {Blackwell}, Tami and {Bouri}, Mohamed and {Brooks}, David and {Buckley-Geer}, Elizabeth and {Castro}, Jose Pe{\~n}ate and {Derwent}, Mark and {Dey}, Arjun and {Dhungana}, Govinda and {Doel}, Peter and {Eisenstein}, Daniel J. and {Fahim}, Nasib and {Garcia-Bellido}, Juan and {Gazta{\~n}aga}, Enrique and {A Gontcho}, Satya Gontcho and {Gutierrez}, Gaston and {H{\"o}rler}, Philipp and {Kehoe}, Robert and {Kisner}, Theodore and {Kremin}, Anthony and {Kronig}, Luzius and {Landriau}, Martin and {Le Guillou}, Laurent and {Martini}, Paul and {Moustakas}, John and {Palanque-Delabrouille}, Nathalie and {Peng}, Xiyan and {Percival}, Will and {Prada}, Francisco and {Allende Prieto}, Carlos and {de Rivera}, Guillermo Gonzalez and {Sanchez}, Eusebio and {Sanchez}, Justo and {Sharples}, Ray and {Soares-Santos}, Marcelle and {Schlafly}, Edward and {Weaver}, Benjamin Alan and {Zhou}, Zhimin and {Zhu}, Yaling and {Zou}, Hu and {DESI Collaboration}},
        title = "{The Robotic Multiobject Focal Plane System of the Dark Energy Spectroscopic Instrument (DESI)}",
      journal = {\aj},
         year = 2023,
        month = jan,
       volume = {165},
       number = {1},
          eid = {9},
        pages = {9},
          doi = {10.3847/1538-3881/ac9ab1},
archivePrefix = {arXiv},
       eprint = {2205.09014},
 primaryClass = {astro-ph.IM},
       adsurl = {https://ui.adsabs.harvard.edu/abs/2023AJ....165....9S}
}

@ARTICLE{Snowmass2013.Levi,
       author = {{Levi}, Michael and {Bebek}, Chris and {Beers}, Timothy and {Blum}, Robert and {Cahn}, Robert and {Eisenstein}, Daniel and {Flaugher}, Brenna and {Honscheid}, Klaus and {Kron}, Richard and {Lahav}, Ofer and {McDonald}, Patrick and {Roe}, Natalie and {Schlegel}, David and {representing the DESI collaboration}},
        title = "{The DESI Experiment, a whitepaper for Snowmass 2013}",
      journal = {arXiv e-prints},
         year = 2013,
        month = aug,
          eid = {arXiv:1308.0847},
        pages = {arXiv:1308.0847},
archivePrefix = {arXiv},
       eprint = {1308.0847},
 primaryClass = {astro-ph.CO},
       adsurl = {https://ui.adsabs.harvard.edu/abs/2013arXiv1308.0847L}
}

@ARTICLE{DESI2016b.Instr,
       author = {{DESI Collaboration} and {Aghamousa}, Amir and {Aguilar}, Jessica and {Ahlen}, Steve and {Alam}, Shadab and {Allen}, Lori E. and {Allende Prieto}, Carlos and {Annis}, James and {Bailey}, Stephen and {Balland}, Christophe and {Ballester}, Otger and {Baltay}, Charles and {Beaufore}, Lucas and {Bebek}, Chris and {Beers}, Timothy C. and {Bell}, Eric F. and {Bernal}, Jos{\'e} Luis and {Besuner}, Robert and {Beutler}, Florian and {Blake}, Chris and {Bleuler}, Hannes and {Blomqvist}, Michael and {Blum}, Robert and {Bolton}, Adam S. and {Briceno}, Cesar and {Brooks}, David and {Brownstein}, Joel R. and {Buckley-Geer}, Elizabeth and {Burden}, Angela and {Burtin}, Etienne and {Busca}, Nicolas G. and {Cahn}, Robert N. and {Cai}, Yan-Chuan and {Cardiel-Sas}, Laia and {Carlberg}, Raymond G. and {Carton}, Pierre-Henri and {Casas}, Ricard and {Castander}, Francisco J. and {Cervantes-Cota}, Jorge L. and {Claybaugh}, Todd M. and {Close}, Madeline and {Coker}, Carl T. and {Cole}, Shaun and {Comparat}, Johan and {Cooper}, Andrew P. and {Cousinou}, M. -C. and {Crocce}, Martin and {Cuby}, Jean-Gabriel and {Cunningham}, Daniel P. and {Davis}, Tamara M. and {Dawson}, Kyle S. and {de la Macorra}, Axel and {De Vicente}, Juan and {Delubac}, Timoth{\'e}e and {Derwent}, Mark and {Dey}, Arjun and {Dhungana}, Govinda and {Ding}, Zhejie and {Doel}, Peter and {Duan}, Yutong T. and {Ealet}, Anne and {Edelstein}, Jerry and {Eftekharzadeh}, Sarah and {Eisenstein}, Daniel J. and {Elliott}, Ann and {Escoffier}, St{\'e}phanie and {Evatt}, Matthew and {Fagrelius}, Parker and {Fan}, Xiaohui and {Fanning}, Kevin and {Farahi}, Arya and {Farihi}, Jay and {Favole}, Ginevra and {Feng}, Yu and {Fernandez}, Enrique and {Findlay}, Joseph R. and {Finkbeiner}, Douglas P. and {Fitzpatrick}, Michael J. and {Flaugher}, Brenna and {Flender}, Samuel and {Font-Ribera}, Andreu and {Forero-Romero}, Jaime E. and {Fosalba}, Pablo and {Frenk}, Carlos S. and {Fumagalli}, Michele and {Gaensicke}, Boris T. and {Gallo}, Giuseppe and {Garcia-Bellido}, Juan and {Gaztanaga}, Enrique and {Pietro Gentile Fusillo}, Nicola and {Gerard}, Terry and {Gershkovich}, Irena and {Giannantonio}, Tommaso and {Gillet}, Denis and {Gonzalez-de-Rivera}, Guillermo and {Gonzalez-Perez}, Violeta and {Gott}, Shelby and {Graur}, Or and {Gutierrez}, Gaston and {Guy}, Julien and {Habib}, Salman and {Heetderks}, Henry and {Heetderks}, Ian and {Heitmann}, Katrin and {Hellwing}, Wojciech A. and {Herrera}, David A. and {Ho}, Shirley and {Holland}, Stephen and {Honscheid}, Klaus and {Huff}, Eric and {Hutchinson}, Timothy A. and {Huterer}, Dragan and {Hwang}, Ho Seong and {Illa Laguna}, Joseph Maria and {Ishikawa}, Yuzo and {Jacobs}, Dianna and {Jeffrey}, Niall and {Jelinsky}, Patrick and {Jennings}, Elise and {Jiang}, Linhua and {Jimenez}, Jorge and {Johnson}, Jennifer and {Joyce}, Richard and {Jullo}, Eric and {Juneau}, St{\'e}phanie and {Kama}, Sami and {Karcher}, Armin and {Karkar}, Sonia and {Kehoe}, Robert and {Kennamer}, Noble and {Kent}, Stephen and {Kilbinger}, Martin and {Kim}, Alex G. and {Kirkby}, David and {Kisner}, Theodore and {Kitanidis}, Ellie and {Kneib}, Jean-Paul and {Koposov}, Sergey and {Kovacs}, Eve and {Koyama}, Kazuya and {Kremin}, Anthony and {Kron}, Richard and {Kronig}, Luzius and {Kueter-Young}, Andrea and {Lacey}, Cedric G. and {Lafever}, Robin and {Lahav}, Ofer and {Lambert}, Andrew and {Lampton}, Michael and {Landriau}, Martin and {Lang}, Dustin and {Lauer}, Tod R. and {Le Goff}, Jean-Marc and {Le Guillou}, Laurent and {Le Van Suu}, Auguste and {Lee}, Jae Hyeon and {Lee}, Su-Jeong and {Leitner}, Daniela and {Lesser}, Michael and {Levi}, Michael E. and {L'Huillier}, Benjamin and {Li}, Baojiu and {Liang}, Ming and {Lin}, Huan and {Linder}, Eric and {Loebman}, Sarah R. and {Luki{\'c}}, Zarija and {Ma}, Jun and {MacCrann}, Niall and {Magneville}, Christophe and {Makarem}, Laleh and {Manera}, Marc and {Manser}, Christopher J. and {Marshall}, Robert and {Martini}, Paul and {Massey}, Richard and {Matheson}, Thomas and {McCauley}, Jeremy and {McDonald}, Patrick and {McGreer}, Ian D. and {Meisner}, Aaron and {Metcalfe}, Nigel and {Miller}, Timothy N. and {Miquel}, Ramon and {Moustakas}, John and {Myers}, Adam and {Naik}, Milind and {Newman}, Jeffrey A. and {Nichol}, Robert C. and {Nicola}, Andrina and {Nicolati da Costa}, Luiz and {Nie}, Jundan and {Niz}, Gustavo and {Norberg}, Peder and {Nord}, Brian and {Norman}, Dara and {Nugent}, Peter and {O'Brien}, Thomas and {Oh}, Minji and {Olsen}, Knut A.~G. and {Padilla}, Cristobal and {Padmanabhan}, Hamsa and {Padmanabhan}, Nikhil and {Palanque-Delabrouille}, Nathalie and {Palmese}, Antonella and {Pappalardo}, Daniel and {P{\^a}ris}, Isabelle and {Park}, Changbom and {Patej}, Anna and {Peacock}, John A. and {Peiris}, Hiranya V. and {Peng}, Xiyan and {Percival}, Will J. and {Perruchot}, Sandrine and {Pieri}, Matthew M. and {Pogge}, Richard and {Pollack}, Jennifer E. and {Poppett}, Claire and {Prada}, Francisco and {Prakash}, Abhishek and {Probst}, Ronald G. and {Rabinowitz}, David and {Raichoor}, Anand and {Ree}, Chang Hee and {Refregier}, Alexandre and {Regal}, Xavier and {Reid}, Beth and {Reil}, Kevin and {Rezaie}, Mehdi and {Rockosi}, Constance M. and {Roe}, Natalie and {Ronayette}, Samuel and {Roodman}, Aaron and {Ross}, Ashley J. and {Ross}, Nicholas P. and {Rossi}, Graziano and {Rozo}, Eduardo and {Ruhlmann-Kleider}, Vanina and {Rykoff}, Eli S. and {Sabiu}, Cristiano and {Samushia}, Lado and {Sanchez}, Eusebio and {Sanchez}, Javier and {Schlegel}, David J. and {Schneider}, Michael and {Schubnell}, Michael and {Secroun}, Aur{\'e}lia and {Seljak}, Uros and {Seo}, Hee-Jong and {Serrano}, Santiago and {Shafieloo}, Arman and {Shan}, Huanyuan and {Sharples}, Ray and {Sholl}, Michael J. and {Shourt}, William V. and {Silber}, Joseph H. and {Silva}, David R. and {Sirk}, Martin M. and {Slosar}, Anze and {Smith}, Alex and {Smoot}, George F. and {Som}, Debopam and {Song}, Yong-Seon and {Sprayberry}, David and {Staten}, Ryan and {Stefanik}, Andy and {Tarle}, Gregory and {Sien Tie}, Suk and {Tinker}, Jeremy L. and {Tojeiro}, Rita and {Valdes}, Francisco and {Valenzuela}, Octavio and {Valluri}, Monica and {Vargas-Magana}, Mariana and {Verde}, Licia and {Walker}, Alistair R. and {Wang}, Jiali and {Wang}, Yuting and {Weaver}, Benjamin A. and {Weaverdyck}, Curtis and {Wechsler}, Risa H. and {Weinberg}, David H. and {White}, Martin and {Yang}, Qian and {Yeche}, Christophe and {Zhang}, Tianmeng and {Zhao}, Gong-Bo and {Zheng}, Yi and {Zhou}, Xu and {Zhou}, Zhimin and {Zhu}, Yaling and {Zou}, Hu and {Zu}, Ying},
        title = "{The DESI Experiment Part II: Instrument Design}",
      journal = {arXiv e-prints},
         year = 2016,
        month = oct,
          eid = {arXiv:1611.00037},
        pages = {arXiv:1611.00037},
archivePrefix = {arXiv},
       eprint = {1611.00037},
 primaryClass = {astro-ph.IM},
       adsurl = {https://ui.adsabs.harvard.edu/abs/2016arXiv161100037D}
}

@ARTICLE{DESI2023a.KP1.SV,
       author = {{DESI Collaboration} and {Adame}, A.~G. and {Aguilar}, J. and {Ahlen}, S. and {Alam}, S. and {Aldering}, G. and {Alexander}, D.~M. and {Alfarsy}, R. and {Allende Prieto}, C. and {Alvarez}, M. and {Alves}, O. and {Anand}, A. and {Andrade-Oliveira}, F. and {Armengaud}, E. and {Asorey}, J. and {Avila}, S. and {Aviles}, A. and {Bailey}, S. and {Balaguera-Antol{\'\i}nez}, A. and {Ballester}, O. and {Baltay}, C. and {Bault}, A. and {Bautista}, J. and {Behera}, J. and {Beltran}, S.~F. and {BenZvi}, S. and {Beraldo e Silva}, L. and {Bermejo-Climent}, J.~R. and {Berti}, A. and {Besuner}, R. and {Beutler}, F. and {Bianchi}, D. and {Blake}, C. and {Blum}, R. and {Bolton}, A.~S. and {Brieden}, S. and {Brodzeller}, A. and {Brooks}, D. and {Brown}, Z. and {Buckley-Geer}, E. and {Burtin}, E. and {Cabayol-Garcia}, L. and {Cai}, Z. and {Canning}, R. and {Cardiel-Sas}, L. and {Carnero Rosell}, A. and {Castander}, F.~J. and {Cervantes-Cota}, J.~L. and {Chabanier}, S. and {Chaussidon}, E. and {Chaves-Montero}, J. and {Chen}, S. and {Chen}, X. and {Chuang}, C. and {Claybaugh}, T. and {Cole}, S. and {Cooper}, A.~P. and {Cuceu}, A. and {Davis}, T.~M. and {Dawson}, K. and {de Belsunce}, R. and {de la Cruz}, R. and {de la Macorra}, A. and {de Mattia}, A. and {Demina}, R. and {Demirbozan}, U. and {DeRose}, J. and {Dey}, A. and {Dey}, B. and {Dhungana}, G. and {Ding}, J. and {Ding}, Z. and {Doel}, P. and {Doshi}, R. and {Douglass}, K. and {Edge}, A. and {Eftekharzadeh}, S. and {Eisenstein}, D.~J. and {Elliott}, A. and {Escoffier}, S. and {Fagrelius}, P. and {Fan}, X. and {Fanning}, K. and {Fawcett}, V.~A. and {Ferraro}, S. and {Ereza}, J. and {Flaugher}, B. and {Font-Ribera}, A. and {Forero-S{\'a}nchez}, D. and {Forero-Romero}, J.~E. and {Frenk}, C.~S. and {G{\"a}nsicke}, B.~T. and {Garc{\'\i}a}, L. {\'A}. and {Garc{\'\i}a-Bellido}, J. and {Garcia-Quintero}, C. and {Garrison}, L.~H. and {Gil-Mar{\'\i}n}, H. and {Golden-Marx}, J. and {Gontcho A Gontcho}, S. and {Gonzalez-Morales}, A.~X. and {Gonzalez-Perez}, V. and {Gordon}, C. and {Graur}, O. and {Green}, D. and {Gruen}, D. and {Guy}, J. and {Hadzhiyska}, B. and {Hahn}, C. and {Han}, J.~J. and {Hanif}, M.~M.~S. and {Herrera-Alcantar}, H.~K. and {Honscheid}, K. and {Hou}, J. and {Howlett}, C. and {Huterer}, D. and {Ir{\v{s}}i{\v{c}}}, V. and {Ishak}, M. and {Jana}, A. and {Jiang}, L. and {Jimenez}, J. and {Jing}, Y.~P. and {Joudaki}, S. and {Jullo}, E. and {Joyce}, R. and {Juneau}, S. and {Kizhuprakkat}, N. and {Kara{\c{c}}ayl{\i}}, N.~G. and {Karim}, T. and {Kehoe}, R. and {Kent}, S. and {Khederlarian}, A. and {Kim}, S. and {Kirkby}, D. and {Kisner}, T. and {Kitaura}, F. and {Kneib}, J. and {Koposov}, S.~E. and {Kov{\'a}cs}, A. and {Kremin}, A. and {Krolewski}, A. and {L'Huillier}, B. and {Lahav}, O. and {Lambert}, A. and {Lamman}, C. and {Lan}, T. -W. and {Landriau}, M. and {Lang}, D. and {Lange}, J.~U. and {Lasker}, J. and {Le Guillou}, L. and {Leauthaud}, A. and {Levi}, M.~E. and {Li}, T.~S. and {Linder}, E. and {Lyons}, A. and {Magneville}, C. and {Manera}, M. and {Manser}, C.~J. and {Margala}, D. and {Martini}, P. and {McDonald}, P. and {Medina}, G.~E. and {Medina-Varela}, L. and {Meisner}, A. and {Mena-Fern{\'a}ndez}, J. and {Meneses-Rizo}, J. and {Mezcua}, M. and {Miquel}, R. and {Montero-Camacho}, P. and {Moon}, J. and {Moore}, S. and {Moustakas}, J. and {Mueller}, E. and {Mundet}, J. and {Mu{\~n}oz-Guti{\'e}rrez}, A. and {Myers}, A.~D. and {Nadathur}, S. and {Napolitano}, L. and {Neveux}, R. and {Newman}, J.~A. and {Nie}, J. and {Niz}, G. and {Norberg}, P. and {Noriega}, H.~E. and {Paillas}, E. and {Palanque-Delabrouille}, N. and {Palmese}, A. and {Zhiwei}, P. and {Parkinson}, D. and {Penmetsa}, S. and {Percival}, W.~J. and {P{\'e}rez-Fern{\'a}ndez}, A. and {P{\'e}rez-R{\`a}fols}, I. and {Pieri}, M. and {Poppett}, C. and {Porredon}, A. and {Prada}, F. and {Pucha}, R. and {Raichoor}, A. and {Ram{\'\i}rez-P{\'e}rez}, C. and {Ramirez-Solano}, S. and {Rashkovetskyi}, M. and {Ravoux}, C. and {Rocher}, A. and {Rockosi}, C. and {Ross}, A.~J. and {Rossi}, G. and {Ruggeri}, R. and {Ruhlmann-Kleider}, V. and {Sabiu}, C.~G. and {Said}, K. and {Saintonge}, A. and {Samushia}, L. and {Sanchez}, E. and {Saulder}, C. and {Schaan}, E. and {Schlafly}, E.~F. and {Schlegel}, D. and {Scholte}, D. and {Schubnell}, M. and {Seo}, H. and {Shafieloo}, A. and {Sharples}, R. and {Sheu}, W. and {Silber}, J. and {Sinigaglia}, F. and {Siudek}, M. and {Slepian}, Z. and {Smith}, A. and {Sprayberry}, D. and {Stephey}, L. and {Su{\'a}rez-P{\'e}rez}, J. and {Sun}, Z. and {Tan}, T. and {Tarl{\'e}}, G. and {Tojeiro}, R. and {Ure{\~n}a-L{\'o}pez}, L.~A. and {Vaisakh}, R. and {Valcin}, D. and {Valdes}, F. and {Valluri}, M. and {Vargas-Maga{\~n}a}, M. and {Variu}, A. and {Verde}, L. and {Walther}, M. and {Wang}, B. and {Wang}, M.~S. and {Weaver}, B.~A. and {Weaverdyck}, N. and {Wechsler}, R.~H. and {White}, M. and {Xie}, Y. and {Yang}, J. and {Y{\`e}che}, C. and {Yu}, J. and {Yuan}, S. and {Zhang}, H. and {Zhang}, Z. and {Zhao}, C. and {Zheng}, Z. and {Zhou}, R. and {Zhou}, Z. and {Zou}, H. and {Zou}, S. and {Zu}, Y. and {DESI Collaboration}},
        title = "{Validation of the Scientific Program for the Dark Energy Spectroscopic Instrument}",
      journal = {\aj},
         year = 2024,
        month = feb,
       volume = {167},
       number = {2},
          eid = {62},
        pages = {62},
          doi = {10.3847/1538-3881/ad0b08},
archivePrefix = {arXiv},
       eprint = {2306.06307},
 primaryClass = {astro-ph.CO},
       adsurl = {https://ui.adsabs.harvard.edu/abs/2024AJ....167...62A}
}

@ARTICLE{DESI_DR1_2025,
       author = {{DESI Collaboration} and {Abdul-Karim}, M. and {Adame}, A.~G. and {Aguado}, D. and {Aguilar}, J. and {Ahlen}, S. and {Alam}, S. and {Aldering}, G. and {Alexander}, D.~M. and {Alfarsy}, R. and {Allen}, L. and {Allende Prieto}, C. and {Alves}, O. and {Anand}, A. and {Andrade}, U. and {Armengaud}, E. and {Avila}, S. and {Aviles}, A. and {Awan}, H. and {Bailey}, S. and {Baleato Lizancos}, A. and {Ballester}, O. and {Bault}, A. and {Bautista}, J. and {BenZvi}, S. and {Beraldo e Silva}, L. and {Bermejo-Climent}, J.~R. and {Beutler}, F. and {Bianchi}, D. and {Blake}, C. and {Blum}, R. and {Bolton}, A.~S. and {Bonici}, M. and {Brieden}, S. and {Brodzeller}, A. and {Brooks}, D. and {Buckley-Geer}, E. and {Burtin}, E. and {Canning}, R. and {Carnero Rosell}, A. and {Carr}, A. and {Carrilho}, P. and {Casas}, L. and {Castander}, F.~J. and {Cereskaite}, R. and {Cervantes-Cota}, J.~L. and {Chaussidon}, E. and {Chaves-Montero}, J. and {Chen}, S. and {Chen}, X. and {Claybaugh}, T. and {Cole}, S. and {Cooper}, A.~P. and {Cousinou}, M. -C. and {Cuceu}, A. and {Davis}, T.~M. and {Dawson}, K.~S. and {de Belsunce}, R. and {de la Cruz}, R. and {de la Macorra}, A. and {de Mattia}, A. and {Deiosso}, N. and {Della Costa}, J. and {Demina}, R. and {Demirbozan}, U. and {DeRose}, J. and {Dey}, A. and {Dey}, B. and {Ding}, J. and {Ding}, Z. and {Doel}, P. and {Douglass}, K. and {Dowicz}, M. and {Ebina}, H. and {Edelstein}, J. and {Eisenstein}, D.~J. and {Elbers}, W. and {Emas}, N. and {Escoffier}, S. and {Fagrelius}, P. and {Fan}, X. and {Fanning}, K. and {Fawcett}, V.~A. and {Fern\textbackslash'andez-Garc\textbackslash'ia}, E. and {Ferraro}, S. and {Findlay}, N. and {Font-Ribera}, A. and {Forero-Romero}, J.~E. and {Forero-S\textbackslash'anchez}, D. and {Frenk}, C.~S. and {G\textbackslash''ansicke}, B.~T. and {Galbany}, L. and {Garc\textbackslash'ia-Bellido}, J. and {Garcia-Quintero}, C. and {Garrison}, L.~H. and {Gazta\textbackslash\raisebox{-0.5ex}\textasciitildenaga}, E. and {Gil-Mar\textbackslash'in}, H. and {Gnedin}, O.~Y. and {Gontcho}, S. Gontcho A and {Gonzalez-Morales}, A.~X. and {Gonzalez-Perez}, V. and {Gordon}, C. and {Graur}, O. and {Green}, D. and {Gruen}, D. and {Gsponer}, R. and {Guandalin}, C. and {Gutierrez}, G. and {Guy}, J. and {Hahn}, C. and {Han}, J.~J. and {Han}, J. and {He}, S. and {Herrera-Alcantar}, H.~K. and {Honscheid}, K. and {Hou}, J. and {Howlett}, C. and {Huterer}, D. and {Ir\textbackslashv\{s\}i\textbackslashv\{c\}}, V. and {Ishak}, M. and {Jacques}, A. and {Jimenez}, J. and {Jing}, Y.~P. and {Joachimi}, B. and {Joudaki}, S. and {Joyce}, R. and {Jullo}, E. and {Juneau}, S. and {Kara\textbackslashc\{c\}ayl\{\textbackslashi\}}, N.~G. and {Karim}, T. and {Kehoe}, R. and {Kent}, S. and {Khederlarian}, A. and {Kirkby}, D. and {Kisner}, T. and {Kitaura}, F. -S. and {Kizhuprakkat}, N. and {Kong}, H. and {Koposov}, S.~E. and {Kremin}, A. and {Krolewski}, A. and {Lahav}, O. and {Lai}, Y. and {Lamman}, C. and {Lan}, T. -W. and {Landriau}, M. and {Lang}, D. and {Lange}, J.~U. and {Lasker}, J. and {Le Goff}, J.~M. and {Le Guillou}, L. and {Leauthaud}, A. and {Levi}, M.~E. and {Li}, S. and {Li}, T.~S. and {Lodha}, K. and {Lokken}, M. and {Luo}, Y. and {Magneville}, C. and {Manera}, M. and {Manser}, C.~J. and {Margala}, D. and {Martini}, P. and {Maus}, M. and {McCullough}, J. and {McDonald}, P. and {Medina}, G.~E. and {Medina-Varela}, L. and {Meisner}, A. and {Mena-Fern\textbackslash'andez}, J. and {Menegas}, A. and {Mezcua}, M. and {Miquel}, R. and {Montero-Camacho}, P. and {Moon}, J. and {Moustakas}, J. and {Mu\textbackslash\raisebox{-0.5ex}\textasciitildenoz-Guti\textbackslash'errez}, A. and {Mu\textbackslash\raisebox{-0.5ex}\textasciitildenoz-Santos}, D. and {Myers}, A.~D. and {Myles}, J. and {Nadathur}, S. and {Najita}, J. and {Napolitano}, L. and {Newman}, J.~A. and {Nikakhtar}, F. and {Nikutta}, R. and {Niz}, G. and {Noriega}, H.~E. and {Padmanabhan}, N. and {Paillas}, E. and {Palanque-Delabrouille}, N. and {Palmese}, A. and {Pan}, J. and {Pan}, Z. and {Parkinson}, D. and {Peacock}, J. and {Percival}, W.~J. and {P\textbackslash'erez-Fern\textbackslash'andez}, A. and {P\textbackslash'erez-R\textbackslash`afols}, I. and {Peterson}, P.},
        title = "{Data Release 1 of the Dark Energy Spectroscopic Instrument}",
      journal = {arXiv e-prints},
         year = 2025,
        month = mar,
          eid = {arXiv:2503.14745},
        pages = {arXiv:2503.14745},
          doi = {10.48550/arXiv.2503.14745},
archivePrefix = {arXiv},
       eprint = {2503.14745},
 primaryClass = {astro-ph.CO},
       adsurl = {https://ui.adsabs.harvard.edu/abs/2025arXiv250314745D}
}

@unpublished{desi_dr2_inprep,
  author = {{DESI Collaboration}},
  title  = {},
  year   = {2026},
  note   = {in prep.}
}

@ARTICLE{Yin2025,
       author = {{Yin}, B. and {Amon}, A. and {Campos}, A. and {Troxel}, M.~A. and {d'Assignies}, W. and {Bernstein}, G.~M. and {Camacho-Ciurana}, G. and {Mau}, S. and {Becker}, M.~R. and {Giannini}, G. and et al.},
        title = "{Dark Energy Survey Year 6 Results: Redshift Calibration of the Weak Lensing Source Galaxies}",
      journal = {arXiv e-prints},
         year = 2025,
        month = oct,
          eid = {arXiv:2510.23566},
        pages = {arXiv:2510.23566},
          doi = {10.48550/arXiv.2510.23566},
archivePrefix = {arXiv},
       eprint = {2510.23566},
 primaryClass = {astro-ph.CO},
       adsurl = {https://scixplorer.org/abs/2025arXiv251023566Y}
}

@article{Medezinski2018,
    author = {Medezinski, Elinor and Oguri, Masamune and
              Nishizawa, Atsushi J. and Speagle, Joshua S. and
              Miyatake, Hironao and Umetsu, Keiichi and
              Leauthaud, Alexie and Murata, Ryoma and
              Mandelbaum, Rachel and Sif{\'o}n, Crist{\'o}bal and
              Strauss, Michael A. and Huang, Song and
              Simet, Melanie and Okabe, Nobuhiro and
              Tanaka, Masayuki and Komiyama, Yutaka},
    title = {{Source selection for cluster weak lensing
              measurements in the Hyper Suprime-Cam survey}},
    journal = {Publications of the Astronomical Society of Japan},
    year = {2018},
    volume = {70},
    number = {2},
    pages = {30},
    doi = {10.1093/pasj/psy009},
    eprint = {1706.00427},
    archivePrefix = {arXiv},
    primaryClass = {astro-ph.CO}
}

@article{Schrabback2018,
    author = {Schrabback, T. and Applegate, D. and
              Dietrich, J. P. and Hoekstra, H. and
              Bocquet, S. and Gonzalez, A. H. and
              von der Linden, A. and McDonald, M. and
              Morrison, C. B. and Raihan, S. F. and
              Allen, S. W. and Bayliss, M. and
              Benson, B. A. and Bleem, L. E. and
              Chiu, I. and Desai, S. and Foley, R. J. and
              de Haan, T. and High, F. W. and Hilbert, S. and
              Mantz, A. B. and Massey, R. and Mohr, J. and
              Reichardt, C. L. and Saro, A. and Simon, P. and
              Stern, C. and Stubbs, C. W. and Zenteno, A.},
    title = {{Cluster mass calibration at high redshift:
              HST weak lensing analysis of 13 distant galaxy
              clusters from the South Pole Telescope
              Sunyaev--Zel'dovich Survey}},
    journal = {Monthly Notices of the Royal Astronomical Society},
    year = {2018},
    volume = {474},
    number = {2},
    pages = {2635--2678},
    doi = {10.1093/mnras/stx2666},
    eprint = {1611.03866},
    archivePrefix = {arXiv},
    primaryClass = {astro-ph.CO}
}

@article{Sanchez_2022,
   title={Dark Energy Survey Year 3 results: Exploiting small-scale information with lensing shear ratios},
   volume={105},
   ISSN={2470-0029},
   url={http://dx.doi.org/10.1103/PhysRevD.105.083529},
   DOI={10.1103/physrevd.105.083529},
   number={8},
   journal={Physical Review D},
   publisher={American Physical Society (APS)},
   author={Sánchez, C. and Prat, J. and Zacharegkas, G. and Pandey, S. and Baxter, E. and Bernstein, G. M. and Blazek, J. and Cawthon, R. and Chang, C. and Krause, E. and Lemos, P. and Park, Y. and Raveri, M. and Sanchez, J. and Troxel, M. A. and Amon, A. and Fang, X. and Friedrich, O. and Gruen, D. and Porredon, A. and Secco, L. F. and Samuroff, S. and Alarcon, A. and Alves, O. and Andrade-Oliveira, F. and Bechtol, K. and Becker, M. R. and Camacho, H. and Campos, A. and Carnero Rosell, A. and Carrasco Kind, M. and Chen, R. and Choi, A. and Crocce, M. and Davis, C. and De Vicente, J. and DeRose, J. and Di Valentino, E. and Diehl, H. T. and Dodelson, S. and Doux, C. and Drlica-Wagner, A. and Eckert, K. and Eifler, T. F. and Elsner, F. and Elvin-Poole, J. and Everett, S. and Ferté, A. and Fosalba, P. and Gatti, M. and Giannini, G. and Gruendl, R. A. and Harrison, I. and Hartley, W. G. and Herner, K. and Huff, E. M. and Huterer, D. and Jarvis, M. and Jain, B. and Kuropatkin, N. and Leget, P.-F. and MacCrann, N. and McCullough, J. and Muir, J. and Myles, J. and Navarro-Alsina, A. and Rollins, R. P. and Roodman, A. and Rosenfeld, R. and Rykoff, E. S. and Sevilla-Noarbe, I. and Sheldon, E. and Shin, T. and Troja, A. and Tutusaus, I. and Varga, T. N. and Wechsler, R. H. and Yanny, B. and Yin, B. and Zhang, Y. and Zuntz, J. and Abbott, T. M. C. and Aguena, M. and Allam, S. and Bacon, D. and Bertin, E. and Bhargava, S. and Brooks, D. and Buckley-Geer, E. and Burke, D. L. and Carretero, J. and Costanzi, M. and da Costa, L. N. and Pereira, M. E. S. and Desai, S. and Dietrich, J. P. and Doel, P. and Evrard, A. E. and Ferrero, I. and Flaugher, B. and Frieman, J. and García-Bellido, J. and Gaztanaga, E. and Gerdes, D. W. and Giannantonio, T. and Gschwend, J. and Gutierrez, G. and Hinton, S. R. and Hollowood, D. L. and Honscheid, K. and Hoyle, B. and James, D. J. and Kuehn, K. and Lahav, O. and Lima, M. and Lin, H. and Maia, M. A. G. and Marshall, J. L. and Martini, P. and Melchior, P. and Menanteau, F. and Miquel, R. and Mohr, J. J. and Morgan, R. and Palmese, A. and Paz-Chinchón, F. and Petravick, D. and Pieres, A. and Plazas Malagón, A. A. and Rodriguez-Monroy, M. and Sanchez, E. and Scarpine, V. and Schubnell, M. and Serrano, S. and Smith, M. and Soares-Santos, M. and Suchyta, E. and Swanson, M. E. C. and Tarle, G. and Thomas, D. and To, C. and },
   year={2022},
   month=Apr }

@misc{desy6_wz,
      title={Dark Energy Survey Year 6 Results: Clustering-redshifts and importance sampling of Self-Organised-Maps $n(z)$ realizations for $3\times2$pt samples}, 
      author={W. d'Assignies and G. M. Bernstein and B. Yin and G. Giannini and A. Alarcon and M. Manera and C. To and M. Yamamoto and N. Weaverdyck and R. Cawthon and M. Gatti and A. Amon and D. Anbajagane and S. Avila and M. R. Becker and K. Bechtol and C. Chang and M. Crocce and J. De Vicente and S. Dodelson and J. Fang and A. Ferté and D. Gruen and E. Legnani and A. Porredon and J. Prat and M. Rodriguez-Monroy and C. Sánchez and T. Schutt and I. Sevilla-Noarbe and D. Sanchez Cid and M. A. Troxel and T. M. C. Abbott and F. Andrade-Oliveira and M. Aguena and O. Alves and D. Bacon and J. Blazek and S. Bocquet and D. Brooks and R. Camilleri and A. Carnero Rosell and M. Carrasco Kind and J. Carretero and F. J. Castander and L. N. da Costa and M. E. da Silva Pereira and T. M. Davis and S. Desai and P. Doel and C. Doux and A. Drlica-Wagner and T. Eifler and J. Elvin-Poole and S. Everett and B. Flaugher and P. Fosalba and J. Frieman and J. Garcia-Bellido and E. Gaztanaga and P. Giles and G. Gutierrez and S. R. Hinton and D. L. Hollowood and K. Honscheid and D. Huterer and B. Jain and D. J. James and K. Kuehn and O. Lahav and S. Lee and J. L. Marshall and J. Mena-Fernandez and F. Menanteau and R. Miquel and J. Muir and J. Myles and R. L. C. Ogando and A. Palmese and M. Paterno and P. Petravick and A. A. Plazas Malagon and M. Raveri and A. Roodman and S. Samuroff and E. Sanchez and E. Sheldon and T. Shin and M. Smith and E. Suchyta and M. E. C. Swanson and G. Tarle and D. Thomas and V. Vikram and A. R. Walker},
      year={2026},
      eprint={2510.23565},
      archivePrefix={arXiv},
      primaryClass={astro-ph.CO},
      url={https://arxiv.org/abs/2510.23565}, 
}

@article{Rau_2023,
   title={Weak lensing tomographic redshift distribution inference for the Hyper Suprime-Cam Subaru Strategic Program three-year shape catalogue},
   volume={524},
   ISSN={1365-2966},
   url={http://dx.doi.org/10.1093/mnras/stad1962},
   DOI={10.1093/mnras/stad1962},
   number={4},
   journal={Monthly Notices of the Royal Astronomical Society},
   publisher={Oxford University Press (OUP)},
   author={Rau, Markus Michael and Dalal, Roohi and Zhang, Tianqing and Li, Xiangchong and Nishizawa, Atsushi J and More, Surhud and Mandelbaum, Rachel and Miyatake, Hironao and Strauss, Michael A and Takada, Masahiro},
   year={2023},
   month={July}, pages={5109–5131} }

@misc{euclid,
      title={Euclid Definition Study Report}, 
      author={R. Laureijs and J. Amiaux and S. Arduini and J. -L. Auguères and J. Brinchmann and R. Cole and M. Cropper and C. Dabin and L. Duvet and A. Ealet and B. Garilli and P. Gondoin and L. Guzzo and J. Hoar and H. Hoekstra and R. Holmes and T. Kitching and T. Maciaszek and Y. Mellier and F. Pasian and W. Percival and J. Rhodes and G. Saavedra Criado and M. Sauvage and R. Scaramella and L. Valenziano and S. Warren and R. Bender and F. Castander and A. Cimatti and O. Le Fèvre and H. Kurki-Suonio and M. Levi and P. Lilje and G. Meylan and R. Nichol and K. Pedersen and V. Popa and R. Rebolo Lopez and H. -W. Rix and H. Rottgering and W. Zeilinger and F. Grupp and P. Hudelot and R. Massey and M. Meneghetti and L. Miller and S. Paltani and S. Paulin-Henriksson and S. Pires and C. Saxton and T. Schrabback and G. Seidel and J. Walsh and N. Aghanim and L. Amendola and J. Bartlett and C. Baccigalupi and J. -P. Beaulieu and K. Benabed and J. -G. Cuby and D. Elbaz and P. Fosalba and G. Gavazzi and A. Helmi and I. Hook and M. Irwin and J. -P. Kneib and M. Kunz and F. Mannucci and L. Moscardini and C. Tao and R. Teyssier and J. Weller and G. Zamorani and M. R. Zapatero Osorio and O. Boulade and J. J. Foumond and A. Di Giorgio and P. Guttridge and A. James and M. Kemp and J. Martignac and A. Spencer and D. Walton and T. Blümchen and C. Bonoli and F. Bortoletto and C. Cerna and L. Corcione and C. Fabron and K. Jahnke and S. Ligori and F. Madrid and L. Martin and G. Morgante and T. Pamplona and E. Prieto and M. Riva and R. Toledo and M. Trifoglio and F. Zerbi and F. Abdalla and M. Douspis and C. Grenet and S. Borgani and R. Bouwens and F. Courbin and J. -M. Delouis and P. Dubath and A. Fontana and M. Frailis and A. Grazian and J. Koppenhöfer and O. Mansutti and M. Melchior and M. Mignoli and J. Mohr and C. Neissner and K. Noddle and M. Poncet and M. Scodeggio and S. Serrano and N. Shane and J. -L. Starck and C. Surace and A. Taylor and G. Verdoes-Kleijn and C. Vuerli and O. R. Williams and A. Zacchei and B. Altieri and I. Escudero Sanz and R. Kohley and T. Oosterbroek and P. Astier and D. Bacon and S. Bardelli and C. Baugh and F. Bellagamba and C. Benoist and D. Bianchi and A. Biviano and E. Branchini and C. Carbone and V. Cardone and D. Clements and S. Colombi and C. Conselice and G. Cresci and N. Deacon and J. Dunlop and C. Fedeli and F. Fontanot and P. Franzetti and C. Giocoli and J. Garcia-Bellido and J. Gow and A. Heavens and P. Hewett and C. Heymans and A. Holland and Z. Huang and O. Ilbert and B. Joachimi and E. Jennins and E. Kerins and A. Kiessling and D. Kirk and R. Kotak and O. Krause and O. Lahav and F. van Leeuwen and J. Lesgourgues and M. Lombardi and M. Magliocchetti and K. Maguire and E. Majerotto and R. Maoli and F. Marulli and S. Maurogordato and H. McCracken and R. McLure and A. Melchiorri and A. Merson and M. Moresco and M. Nonino and P. Norberg and J. Peacock and R. Pello and M. Penny and V. Pettorino and C. Di Porto and L. Pozzetti and C. Quercellini and M. Radovich and A. Rassat and N. Roche and S. Ronayette and E. Rossetti and B. Sartoris and P. Schneider and E. Semboloni and S. Serjeant and F. Simpson and C. Skordis and G. Smadja and S. Smartt and P. Spano and S. Spiro and M. Sullivan and A. Tilquin and R. Trotta and L. Verde and Y. Wang and G. Williger and G. Zhao and J. Zoubian and E. Zucca},
      year={2011},
      eprint={1110.3193},
      archivePrefix={arXiv},
      primaryClass={astro-ph.CO},
      url={https://arxiv.org/abs/1110.3193}, 
}

@ARTICLE{RomanROTAC2025,
       author = {{ROTAC}},
        title = "{Roman Observations Time Allocation Committee: Final Report and Recommendations}",
      journal = {arXiv e-prints},
         year = 2025,
        month = may,
          eid = {arXiv:2505.10574},
        pages = {arXiv:2505.10574},
          doi = {10.48550/arXiv.2505.10574},
archivePrefix = {arXiv},
       eprint = {2505.10574},
 primaryClass = {astro-ph.IM},
       adsurl = {https://ui.adsabs.harvard.edu/abs/2025arXiv250510574O}
}

@ARTICLE{Sohn2026,
       author = {{Sohn}, Jubee and {Dell'Antonio}, Ian P. and {Geller}, Margaret J.},
        title = "{Weak Lensing Spectrotomography: A1767 and A2065}",
      journal = {Journal of Korean Astronomical Society},
         year = 2026,
        month = jun,
       volume = {59},
        pages = {239-251},
          doi = {10.5303/JKAS.2026.59.1.239},
archivePrefix = {arXiv},
       eprint = {2606.12613},
 primaryClass = {astro-ph.CO},
       adsurl = {https://scixplorer.org/abs/2026JKAS...59..239S}
}

@ARTICLE{wright2025,
       author = {{Wright}, Angus H. and {St{\"o}lzner}, Benjamin and {Asgari}, Marika and {Bilicki}, Maciej and {Giblin}, Benjamin and {Heymans}, Catherine and {Hildebrandt}, Hendrik and {Hoekstra}, Henk and {Joachimi}, Benjamin and {Kuijken}, Konrad and {Li}, Shun-Sheng and {Reischke}, Robert and {von Wietersheim-Kramsta}, Maximilian and {Yoon}, Mijin and {Burger}, Pierre and {Chisari}, Nora Elisa and {de Jong}, Jelte and {Dvornik}, Andrej and {Georgiou}, Christos and {Harnois-D{\'e}raps}, Joachim and {Jalan}, Priyanka and {William}, Anjitha John and {Joudaki}, Shahab and {Lesci}, Giorgio Francesco and {Linke}, Laila and {Loureiro}, Arthur and {Mahony}, Constance and {Maturi}, Matteo and {Miller}, Lance and {Moscardini}, Lauro and {Napolitano}, Nicola R. and {Porth}, Lucas and {Radovich}, Mario and {Schneider}, Peter and {Tr{\"o}ster}, Tilman and {Valentijn}, Edwin and {Wittje}, Anna and {Yan}, Ziang and {Zhang}, Yun-Hao},
        title = "{KiDS-Legacy: Cosmological constraints from cosmic shear with the complete Kilo-Degree Survey}",
      journal = {\aap},
         year = 2025,
        month = nov,
       volume = {703},
          eid = {A158},
        pages = {A158},
          doi = {10.1051/0004-6361/202554908},
archivePrefix = {arXiv},
       eprint = {2503.19441},
 primaryClass = {astro-ph.CO},
       adsurl = {https://ui.adsabs.harvard.edu/abs/2025A&A...703A.158W}
}

@ARTICLE{Wright2025b,
       author = {{Wright}, Angus H. and {Hildebrandt}, Hendrik and {van den Busch}, Jan Luca and {Bilicki}, Maciej and {Heymans}, Catherine and {Joachimi}, Benjamin and {Mahony}, Constance and {Reischke}, Robert and {St{\"o}lzner}, Benjamin and {Wittje}, Anna and et al.},
        title = "{KiDS-Legacy: Redshift distributions and their calibration}",
      journal = {\aap},
         year = 2025,
        month = nov,
       volume = {703},
          eid = {A144},
        pages = {A144},
          doi = {10.1051/0004-6361/202554909},
archivePrefix = {arXiv},
       eprint = {2503.19440},
 primaryClass = {astro-ph.CO},
       adsurl = {https://scixplorer.org/abs/2025A&A...703A.144W}
}

@misc{dalal_hyper_2023,
	title = {Hyper {Suprime}-{Cam} {Year} 3 {Results}: {Cosmology} from {Cosmic} {Shear} {Power} {Spectra}},
	shorttitle = {Hyper {Suprime}-{Cam} {Year} 3 {Results}},
	url = {http://arxiv.org/abs/2304.00701},
	language = {en},
	urldate = {2024-05-13},
	publisher = {arXiv},
	author = {Dalal, Roohi and Li, Xiangchong and Nicola, Andrina and Zuntz, Joe and Strauss, Michael A. and Sugiyama, Sunao and Zhang, Tianqing and Rau, Markus M. and Mandelbaum, Rachel and Takada, Masahiro and More, Surhud and Miyatake, Hironao and Kannawadi, Arun and Shirasaki, Masato and Taniguchi, Takanori and Takahashi, Ryuichi and Osato, Ken and Hamana, Takashi and Oguri, Masamune and Nishizawa, Atsushi J. and Malagón, Andrés A. Plazas and Sunayama, Tomomi and Alonso, David and Slosar, Anže and Armstrong, Robert and Bosch, James and Komiyama, Yutaka and Lupton, Robert H. and Lust, Nate B. and MacArthur, Lauren A. and Miyazaki, Satoshi and Murayama, Hitoshi and Nishimichi, Takahiro and Okura, Yuki and Price, Paul A. and Tait, Philip J. and Tanaka, Masayuki and Wang, Shiang-Yu},
	month = apr,
	year = {2023},
	note = {arXiv:2304.00701 [astro-ph]},
}

@ARTICLE{desc_srd,
       author = {{The LSST Dark Energy Science Collaboration} and {Mandelbaum}, Rachel and {Eifler}, Tim and {Hlo{\v{z}}ek}, Ren{\'e}e and {Collett}, Thomas and {Gawiser}, Eric and {Scolnic}, Daniel and {Alonso}, David and {Awan}, Humna and {Biswas}, Rahul and {Blazek}, Jonathan and {Burchat}, Patricia and {Chisari}, Nora Elisa and {Dell'Antonio}, Ian and {Digel}, Seth and {Frieman}, Josh and {Goldstein}, Daniel A. and {Hook}, Isobel and {Ivezi{\'c}}, {\v{Z}}eljko and {Kahn}, Steven M. and {Kamath}, Sowmya and {Kirkby}, David and {Kitching}, Thomas and {Krause}, Elisabeth and {Leget}, Pierre-Fran{\c{c}}ois and {Marshall}, Philip J. and {Meyers}, Joshua and {Miyatake}, Hironao and {Newman}, Jeffrey A. and {Nichol}, Robert and {Rykoff}, Eli and {Sanchez}, F. Javier and {Slosar}, An{\v{z}}e and {Sullivan}, Mark and {Troxel}, M.~A.},
        title = "{The LSST Dark Energy Science Collaboration (DESC) Science Requirements Document}",
      journal = {arXiv e-prints},
         year = 2018,
        month = sep,
          eid = {arXiv:1809.01669},
        pages = {arXiv:1809.01669},
          doi = {10.48550/arXiv.1809.01669},
archivePrefix = {arXiv},
       eprint = {1809.01669},
 primaryClass = {astro-ph.CO},
       adsurl = {https://ui.adsabs.harvard.edu/abs/2018arXiv180901669T}
}

@ARTICLE{Sun2023,
       author = {{Sun}, Zeyang and {Zhang}, Pengjie and {Dong}, Fuyu and {Yao}, Ji and {Shan}, Huanyuan and {Jullo}, Eric and {Kneib}, Jean-Paul and {Yin}, Boyan},
        title = "{An Unbiased Method of Measuring the Ratio of Two Data Sets}",
      journal = {\apjs},
         year = 2023,
        month = aug,
       volume = {267},
       number = {2},
          eid = {21},
        pages = {21},
          doi = {10.3847/1538-4365/acda2a},
archivePrefix = {arXiv},
       eprint = {2210.13717},
 primaryClass = {astro-ph.CO},
       adsurl = {https://ui.adsabs.harvard.edu/abs/2023ApJS..267...21S}
}

@ARTICLE{Shirasaki2017,
       author = {{Shirasaki}, Masato and {Takada}, Masahiro and {Miyatake}, Hironao and {Takahashi}, Ryuichi and {Hamana}, Takashi and {Nishimichi}, Takahiro and {Murata}, Ryoma},
        title = "{Robust covariance estimation of galaxy-galaxy weak lensing: validation and limitation of jackknife covariance}",
      journal = {\mnras},
         year = 2017,
        month = sep,
       volume = {470},
       number = {3},
        pages = {3476-3496},
          doi = {10.1093/mnras/stx1477},
archivePrefix = {arXiv},
       eprint = {1607.08679},
 primaryClass = {astro-ph.CO},
       adsurl = {https://ui.adsabs.harvard.edu/abs/2017MNRAS.470.3476S}
}

@ARTICLE{Umetsu2014,
       author = {{Umetsu}, Keiichi and {Medezinski}, Elinor and {Nonino}, Mario and {Merten}, Julian and {Postman}, Marc and {Meneghetti}, Massimo and {Donahue}, Megan and {Czakon}, Nicole and {Molino}, Alberto and {Seitz}, Stella and {Gruen}, Daniel and {Lemze}, Doron and {Balestra}, Italo and {Ben{\'\i}tez}, Narciso and {Biviano}, Andrea and {Broadhurst}, Tom and {Ford}, Holland and {Grillo}, Claudio and {Koekemoer}, Anton and {Melchior}, Peter and {Mercurio}, Amata and {Moustakas}, John and {Rosati}, Piero and {Zitrin}, Adi},
        title = "{CLASH: Weak-lensing Shear-and-magnification Analysis of 20 Galaxy Clusters}",
      journal = {\apj},
         year = 2014,
        month = nov,
       volume = {795},
       number = {2},
          eid = {163},
        pages = {163},
          doi = {10.1088/0004-637X/795/2/163},
archivePrefix = {arXiv},
       eprint = {1404.1375},
 primaryClass = {astro-ph.CO},
       adsurl = {https://ui.adsabs.harvard.edu/abs/2014ApJ...795..163U}
}

@ARTICLE{Hoekstra2015,
       author = {{Hoekstra}, Henk and {Herbonnet}, Ricardo and {Muzzin}, Adam and {Babul}, Arif and {Mahdavi}, Andi and {Viola}, Massimo and {Cacciato}, Marcello},
        title = "{The Canadian Cluster Comparison Project: detailed study of systematics and updated weak lensing masses}",
      journal = {\mnras},
         year = 2015,
        month = may,
       volume = {449},
       number = {1},
        pages = {685-714},
          doi = {10.1093/mnras/stv275},
archivePrefix = {arXiv},
       eprint = {1502.01883},
 primaryClass = {astro-ph.CO},
       adsurl = {https://ui.adsabs.harvard.edu/abs/2015MNRAS.449..685H}
}

@ARTICLE{Applegate2014,
       author = {{Applegate}, Douglas E. and {von der Linden}, Anja and {Kelly}, Patrick L. and {Allen}, Mark T. and {Allen}, Steven W. and {Burchat}, Patricia R. and {Burke}, David L. and {Ebeling}, Harald and {Mantz}, Adam and {Morris}, R. Glenn},
        title = "{Weighing the Giants - III. Methods and measurements of accurate galaxy cluster weak-lensing masses}",
      journal = {\mnras},
         year = 2014,
        month = mar,
       volume = {439},
       number = {1},
        pages = {48-72},
          doi = {10.1093/mnras/stt2129},
archivePrefix = {arXiv},
       eprint = {1208.0605},
 primaryClass = {astro-ph.CO},
       adsurl = {https://ui.adsabs.harvard.edu/abs/2014MNRAS.439...48A}
}

@ARTICLE{Mandelbaum2010,
       author = {{Mandelbaum}, Rachel and {Seljak}, Uro{\v{s}} and {Baldauf}, Tobias and {Smith}, Robert E.},
        title = "{Precision cluster mass determination from weak lensing}",
      journal = {\mnras},
         year = 2010,
        month = jul,
       volume = {405},
       number = {3},
        pages = {2078-2102},
          doi = {10.1111/j.1365-2966.2010.16619.x},
archivePrefix = {arXiv},
       eprint = {0911.4972},
 primaryClass = {astro-ph.CO},
       adsurl = {https://ui.adsabs.harvard.edu/abs/2010MNRAS.405.2078M}
}

@ARTICLE{Medezinski2007,
       author = {{Medezinski}, Elinor and {Broadhurst}, Tom and {Umetsu}, Keiichi and {Coe}, Dan and {Ben{\'\i}tez}, Narciso and {Ford}, Holland and {Rephaeli}, Yoel and {Arimoto}, Nobuo and {Kong}, Xu},
        title = "{Using Weak-Lensing Dilution to Improve Measurements of the Luminous and Dark Matter in A1689}",
      journal = {\apj},
         year = 2007,
        month = jul,
       volume = {663},
       number = {2},
        pages = {717-733},
          doi = {10.1086/518638},
archivePrefix = {arXiv},
       eprint = {astro-ph/0608499},
 primaryClass = {astro-ph},
       adsurl = {https://ui.adsabs.harvard.edu/abs/2007ApJ...663..717M}
}

@ARTICLE{Bocquet2024,
       author = {{Bocquet}, S. and {Grandis}, S. and {Bleem}, L.~E. and {Klein}, M. and {Mohr}, J.~J. and {Aguena}, M. and {Alarcon}, A. and {Allam}, S. and {Allen}, S.~W. and {Alves}, O. and {Amon}, A. and {Ansarinejad}, B. and {Bacon}, D. and {Bayliss}, M. and {Bechtol}, K. and {Becker}, M.~R. and {Benson}, B.~A. and {Bernstein}, G.~M. and {Brodwin}, M. and {Brooks}, D. and {Campos}, A. and {Canning}, R.~E.~A. and {Carlstrom}, J.~E. and {Carnero Rosell}, A. and {Carrasco Kind}, M. and {Carretero}, J. and {Cawthon}, R. and {Chang}, C. and {Chen}, R. and {Choi}, A. and {Cordero}, J. and {Costanzi}, M. and {da Costa}, L.~N. and {Pereira}, M.~E.~S. and {Davis}, C. and {DeRose}, J. and {Desai}, S. and {de Haan}, T. and {De Vicente}, J. and {Diehl}, H.~T. and {Dodelson}, S. and {Doel}, P. and {Doux}, C. and {Drlica-Wagner}, A. and {Eckert}, K. and {Elvin-Poole}, J. and {Everett}, S. and {Ferrero}, I. and {Fert{\'e}}, A. and {Flores}, A.~M. and {Frieman}, J. and {Garc{\'\i}a-Bellido}, J. and {Gatti}, M. and {Giannini}, G. and {Gladders}, M.~D. and {Gruen}, D. and {Gruendl}, R.~A. and {Harrison}, I. and {Hartley}, W.~G. and {Herner}, K. and {Hinton}, S.~R. and {Hollowood}, D.~L. and {Holzapfel}, W.~L. and {Honscheid}, K. and {Huang}, N. and {Huff}, E.~M. and {James}, D.~J. and {Jarvis}, M. and {Khullar}, G. and {Kim}, K. and {Kraft}, R. and {Kuehn}, K. and {Kuropatkin}, N. and {K{\'e}ruzor{\'e}}, F. and {Lee}, S. and {Leget}, P.-F. and {MacCrann}, N. and {Mahler}, G. and {Mantz}, A. and {Marshall}, J.~L. and {McCullough}, J. and {McDonald}, M. and {Mena-Fern{\'a}ndez}, J. and {Miquel}, R. and {Myles}, J. and {Navarro-Alsina}, A. and {Ogando}, R.~L.~C. and {Palmese}, A. and {Pandey}, S. and {Pieres}, A. and {Plazas Malag{\'o}n}, A.~A. and {Prat}, J. and {Raveri}, M. and {Reichardt}, C.~L. and {Roberson}, J. and {Rollins}, R.~P. and {Romer}, A.~K. and {Romero}, C. and {Roodman}, A. and {Ross}, A.~J. and {Rykoff}, E.~S. and {Salvati}, L. and {S{\'a}nchez}, C. and {Sanchez}, E. and {Sanchez Cid}, D. and {Saro}, A. and {Schrabback}, T. and {Schubnell}, M. and {Secco}, L.~F. and {Sevilla-Noarbe}, I. and {Sharon}, K. and {Sheldon}, E. and {Shin}, T. and {Smith}, M. and {Somboonpanyakul}, T. and {Stalder}, B. and {Stark}, A.~A. and {Strazzullo}, V. and {Suchyta}, E. and {Swanson}, M.~E.~C. and {Tarle}, G. and {To}, C. and {Troxel}, M.~A. and {Tutusaus}, I. and {Varga}, T.~N. and {von der Linden}, A. and {Weaverdyck}, N. and {Weller}, J. and {Wiseman}, P. and {Yanny}, B. and {Yin}, B. and {Young}, M. and {Zhang}, Y. and {Zuntz}, J. and {(The DES} and {SPT Collaborations)}},
        title = "{SPT clusters with DES and HST weak lensing. I. Cluster lensing and Bayesian population modeling of multiwavelength cluster datasets}",
      journal = {\prd},
         year = 2024,
        month = oct,
       volume = {110},
       number = {8},
          eid = {083509},
        pages = {083509},
          doi = {10.1103/PhysRevD.110.083509},
archivePrefix = {arXiv},
       eprint = {2310.12213},
 primaryClass = {astro-ph.CO},
       adsurl = {https://ui.adsabs.harvard.edu/abs/2024PhRvD.110h3509B}
}

@ARTICLE{Ross2025,
       author = {{Ross}, A.~J. and {Aguilar}, J. and {Ahlen}, S. and {Alam}, S. and {Anand}, A. and {Bailey}, S. and {Bianchi}, D. and {Brieden}, S. and {Brooks}, D. and {Burtin}, E. and {Carnero Rosell}, A. and {Chaussidon}, E. and {Claybaugh}, T. and {Cole}, S. and {Dawson}, K. and {de la Macorra}, A. and {de Mattia}, A. and {Dey}, A. and {Dey}, B. and {Doel}, P. and {Fanning}, K. and {Ferraro}, S. and {Ereza}, J. and {Font-Ribera}, A. and {Forero-Romero}, J.~E. and {Gazta{\~n}aga}, E. and {Gil-Mar{\'\i}n}, H. and {Gontcho A Gontcho}, S. and {Gonzalez-Morales}, A.~X. and {Guy}, J. and {Hahn}, C. and {Heydenreich}, S. and {Honscheid}, K. and {Howlett}, C. and {Ishak}, M. and {Karim}, T. and {Kirkby}, D. and {Kisner}, T. and {Kong}, H. and {Kremin}, A. and {Krolewski}, A. and {Lambert}, A. and {Landriau}, M. and {Lasker}, J. and {Guillou}, L.~L. and {Levi}, M.~E. and {Manera}, M. and {Martini}, P. and {McDonald}, P. and {Meisner}, A. and {Miquel}, R. and {Moon}, J. and {Moustakas}, J. and {Mu{\~n}oz-Guti{\'e}rrez}, A. and {Myers}, A.~D. and {Nadathur}, S. and {Napolitano}, L. and {Newman}, J.~A. and {Nie}, J. and {Niz}, G. and {Palanque-Delabrouille}, N. and {Percival}, W.~J. and {Poppett}, C. and {Prada}, F. and {Raichoor}, A. and {Ravoux}, C. and {Rezaie}, M. and {Rosado-Marin}, A. and {Rossi}, G. and {Samushia}, L. and {Sanchez}, E. and {Schlafly}, E.~F. and {Schlegel}, D. and {Seo}, H. and {Smith}, A. and {Sprayberry}, D. and {Tarl{\'e}}, G. and {Valcin}, D. and {Vargas-Maga{\~n}a}, M. and {Weaver}, B.~A. and {Wilson}, M.~J. and {Yu}, J. and {Zarrouk}, P. and {Zhao}, C. and {Zhou}, R. and {Zou}, H.},
        title = "{The construction of large-scale structure catalogs for the Dark Energy Spectroscopic Instrument}",
      journal = {\jcap},
         year = 2025,
        month = jan,
       volume = {2025},
       number = {1},
          eid = {125},
        pages = {125},
          doi = {10.1088/1475-7516/2025/01/125},
archivePrefix = {arXiv},
       eprint = {2405.16593},
 primaryClass = {astro-ph.CO},
       adsurl = {https://ui.adsabs.harvard.edu/abs/2025JCAP...01..125R}
}

@ARTICLE{desi_elg,
       author = {{Raichoor}, A. and {Moustakas}, J. and {Newman}, Jeffrey A. and {Karim}, T. and {Ahlen}, S. and {Alam}, Shadab and {Bailey}, S. and {Brooks}, D. and {Dawson}, K. and {de la Macorra}, A. and {de Mattia}, A. and {Dey}, A. and {Dey}, Biprateep and {Dhungana}, G. and {Eftekharzadeh}, S. and {Eisenstein}, D.~J. and {Fanning}, K. and {Font-Ribera}, A. and {Garc{\'\i}a-Bellido}, J. and {Gazta{\~n}aga}, E. and {A Gontcho}, S. Gontcho and {Guy}, J. and {Honscheid}, K. and {Ishak}, M. and {Kehoe}, R. and {Kisner}, T. and {Kremin}, Anthony and {Lan}, Ting-Wen and {Landriau}, M. and {Le Guillou}, L. and {Levi}, Michael E. and {Magneville}, C. and {Manera}, M. and {Martini}, P. and {Meisner}, Aaron M. and {Myers}, Adam D. and {Nie}, Jundan and {Palanque-Delabrouille}, N. and {Percival}, W.~J. and {Poppett}, C. and {Prada}, F. and {Ross}, A.~J. and {Ruhlmann-Kleider}, V. and {Sabiu}, C.~G. and {Schlafly}, E.~F. and {Schlegel}, D. and {Tarl{\'e}}, Gregory and {Weaver}, B.~A. and {Y{\`e}che}, Christophe and {Zhou}, Rongpu and {Zhou}, Zhimin and {Zou}, H.},
        title = "{Target Selection and Validation of DESI Emission Line Galaxies}",
      journal = {\aj},
         year = 2023,
        month = mar,
       volume = {165},
       number = {3},
          eid = {126},
        pages = {126},
          doi = {10.3847/1538-3881/acb213},
archivePrefix = {arXiv},
       eprint = {2208.08513},
 primaryClass = {astro-ph.CO},
       adsurl = {https://ui.adsabs.harvard.edu/abs/2023AJ....165..126R}
}

@ARTICLE{desi_bgs,
       author = {{Hahn}, ChangHoon and {Wilson}, Michael J. and {Ruiz-Macias}, Omar and {Cole}, Shaun and {Weinberg}, David H. and {Moustakas}, John and {Kremin}, Anthony and {Tinker}, Jeremy L. and {Smith}, Alex and {Wechsler}, Risa H. and {Ahlen}, Steven and {Alam}, Shadab and {Bailey}, Stephen and {Brooks}, David and {Cooper}, Andrew P. and {Davis}, Tamara M. and {Dawson}, Kyle and {Dey}, Arjun and {Dey}, Biprateep and {Eftekharzadeh}, Sarah and {Eisenstein}, Daniel J. and {Fanning}, Kevin and {Forero-Romero}, Jaime E. and {Frenk}, Carlos S. and {Gazta{\~n}aga}, Enrique and {A Gontcho}, Satya Gontcho and {Guy}, Julien and {Honscheid}, Klaus and {Ishak}, Mustapha and {Juneau}, St{\'e}phanie and {Kehoe}, Robert and {Kisner}, Theodore and {Lan}, Ting-Wen and {Landriau}, Martin and {Le Guillou}, Laurent and {Levi}, Michael E. and {Magneville}, Christophe and {Martini}, Paul and {Meisner}, Aaron and {Myers}, Adam D. and {Nie}, Jundan and {Norberg}, Peder and {Palanque-Delabrouille}, Nathalie and {Percival}, Will J. and {Poppett}, Claire and {Prada}, Francisco and {Raichoor}, Anand and {Ross}, Ashley J. and {Gaines}, Sasha and {Saulder}, Christoph and {Schlafly}, Eddie and {Schlegel}, David and {Sierra-Porta}, David and {Tarle}, Gregory and {Weaver}, Benjamin A. and {Y{\`e}che}, Christophe and {Zarrouk}, Pauline and {Zhou}, Rongpu and {Zhou}, Zhimin and {Zou}, Hu},
        title = "{The DESI Bright Galaxy Survey: Final Target Selection, Design, and Validation}",
      journal = {\aj},
         year = 2023,
        month = jun,
       volume = {165},
       number = {6},
          eid = {253},
        pages = {253},
          doi = {10.3847/1538-3881/accff8},
archivePrefix = {arXiv},
       eprint = {2208.08512},
 primaryClass = {astro-ph.CO},
       adsurl = {https://ui.adsabs.harvard.edu/abs/2023AJ....165..253H}
}

@ARTICLE{desi_lrg,
       author = {{Zhou}, Rongpu and {Dey}, Biprateep and {Newman}, Jeffrey A. and {Eisenstein}, Daniel J. and {Dawson}, K. and {Bailey}, S. and {Berti}, A. and {Guy}, J. and {Lan}, Ting-Wen and {Zou}, H. and {Aguilar}, J. and {Ahlen}, S. and {Alam}, Shadab and {Brooks}, D. and {de la Macorra}, A. and {Dey}, A. and {Dhungana}, G. and {Fanning}, K. and {Font-Ribera}, A. and {Gontcho}, S. Gontcho A. and {Honscheid}, K. and {Ishak}, Mustapha and {Kisner}, T. and {Kov{\'a}cs}, A. and {Kremin}, A. and {Landriau}, M. and {Levi}, Michael E. and {Magneville}, C. and {Manera}, Marc and {Martini}, P. and {Meisner}, Aaron M. and {Miquel}, R. and {Moustakas}, J. and {Myers}, Adam D. and {Nie}, Jundan and {Palanque-Delabrouille}, N. and {Percival}, W.~J. and {Poppett}, C. and {Prada}, F. and {Raichoor}, A. and {Ross}, A.~J. and {Schlafly}, E. and {Schlegel}, D. and {Schubnell}, M. and {Tarl{\'e}}, Gregory and {Weaver}, B.~A. and {Wechsler}, R.~H. and {Y{\'e}che}, Christophe and {Zhou}, Zhimin},
        title = "{Target Selection and Validation of DESI Luminous Red Galaxies}",
      journal = {\aj},
         year = 2023,
        month = feb,
       volume = {165},
       number = {2},
          eid = {58},
        pages = {58},
          doi = {10.3847/1538-3881/aca5fb},
archivePrefix = {arXiv},
       eprint = {2208.08515},
 primaryClass = {astro-ph.CO},
       adsurl = {https://ui.adsabs.harvard.edu/abs/2023AJ....165...58Z}
}

@ARTICLE{Dey2019,
       author = {{Dey}, Arjun and {Schlegel}, David J. and {Lang}, Dustin and {Blum}, Robert and {Burleigh}, Kaylan and {Fan}, Xiaohui and {Findlay}, Joseph R. and {Finkbeiner}, Doug and {Herrera}, David and {Juneau}, St{\'e}phanie and {Landriau}, Martin and {Levi}, Michael and {McGreer}, Ian and {Meisner}, Aaron and {Myers}, Adam D. and {Moustakas}, John and {Nugent}, Peter and {Patej}, Anna and {Schlafly}, Edward F. and {Walker}, Alistair R. and {Valdes}, Francisco and {Weaver}, Benjamin A. and {Y{\`e}che}, Christophe and {Zou}, Hu and {Zhou}, Xu and {Abareshi}, Behzad and {Abbott}, T.~M.~C. and {Abolfathi}, Bela and {Aguilera}, C. and {Alam}, Shadab and {Allen}, Lori and {Alvarez}, A. and {Annis}, James and {Ansarinejad}, Behzad and {Aubert}, Marie and {Beechert}, Jacqueline and {Bell}, Eric F. and {BenZvi}, Segev Y. and {Beutler}, Florian and {Bielby}, Richard M. and {Bolton}, Adam S. and {Brice{\~n}o}, C{\'e}sar and {Buckley-Geer}, Elizabeth J. and {Butler}, Karen and {Calamida}, Annalisa and {Carlberg}, Raymond G. and {Carter}, Paul and {Casas}, Ricard and {Castander}, Francisco J. and {Choi}, Yumi and {Comparat}, Johan and {Cukanovaite}, Elena and {Delubac}, Timoth{\'e}e and {DeVries}, Kaitlin and {Dey}, Sharmila and {Dhungana}, Govinda and {Dickinson}, Mark and {Ding}, Zhejie and {Donaldson}, John B. and {Duan}, Yutong and {Duckworth}, Christopher J. and {Eftekharzadeh}, Sarah and {Eisenstein}, Daniel J. and {Etourneau}, Thomas and {Fagrelius}, Parker A. and {Farihi}, Jay and {Fitzpatrick}, Mike and {Font-Ribera}, Andreu and {Fulmer}, Leah and {G{\"a}nsicke}, Boris T. and {Gaztanaga}, Enrique and {George}, Koshy and {Gerdes}, David W. and {Gontcho}, Satya Gontcho A. and {Gorgoni}, Claudio and {Green}, Gregory and {Guy}, Julien and {Harmer}, Diane and {Hernandez}, M. and {Honscheid}, Klaus and {Huang}, Lijuan Wendy and {James}, David J. and {Jannuzi}, Buell T. and {Jiang}, Linhua and {Joyce}, Richard and {Karcher}, Armin and {Karkar}, Sonia and {Kehoe}, Robert and {Kneib}, Jean-Paul and {Kueter-Young}, Andrea and {Lan}, Ting-Wen and {Lauer}, Tod R. and {Le Guillou}, Laurent and {Le Van Suu}, Auguste and {Lee}, Jae Hyeon and {Lesser}, Michael and {Perreault Levasseur}, Laurence and {Li}, Ting S. and {Mann}, Justin L. and {Marshall}, Robert and {Mart{\'\i}nez-V{\'a}zquez}, C.~E. and {Martini}, Paul and {du Mas des Bourboux}, H{\'e}lion and {McManus}, Sean and {Meier}, Tobias Gabriel and {M{\'e}nard}, Brice and {Metcalfe}, Nigel and {Mu{\~n}oz-Guti{\'e}rrez}, Andrea and {Najita}, Joan and {Napier}, Kevin and {Narayan}, Gautham and {Newman}, Jeffrey A. and {Nie}, Jundan and {Nord}, Brian and {Norman}, Dara J. and {Olsen}, Knut A.~G. and {Paat}, Anthony and {Palanque-Delabrouille}, Nathalie and {Peng}, Xiyan and {Poppett}, Claire L. and {Poremba}, Megan R. and {Prakash}, Abhishek and {Rabinowitz}, David and {Raichoor}, Anand and {Rezaie}, Mehdi and {Robertson}, A.~N. and {Roe}, Natalie A. and {Ross}, Ashley J. and {Ross}, Nicholas P. and {Rudnick}, Gregory and {Safonova}, Sasha and {Saha}, Abhijit and {S{\'a}nchez}, F. Javier and {Savary}, Elodie and {Schweiker}, Heidi and {Scott}, Adam and {Seo}, Hee-Jong and {Shan}, Huanyuan and {Silva}, David R. and {Slepian}, Zachary and {Soto}, Christian and {Sprayberry}, David and {Staten}, Ryan and {Stillman}, Coley M. and {Stupak}, Robert J. and {Summers}, David L. and {Sien Tie}, Suk and {Tirado}, H. and {Vargas-Maga{\~n}a}, Mariana and {Vivas}, A. Katherina and {Wechsler}, Risa H. and {Williams}, Doug and {Yang}, Jinyi and {Yang}, Qian and {Yapici}, Tolga and {Zaritsky}, Dennis and {Zenteno}, A. and {Zhang}, Kai and {Zhang}, Tianmeng and {Zhou}, Rongpu and {Zhou}, Zhimin},
        title = "{Overview of the DESI Legacy Imaging Surveys}",
      journal = {\aj},
         year = 2019,
        month = may,
       volume = {157},
       number = {5},
          eid = {168},
        pages = {168},
          doi = {10.3847/1538-3881/ab089d},
archivePrefix = {arXiv},
       eprint = {1804.08657},
 primaryClass = {astro-ph.IM},
       adsurl = {https://ui.adsabs.harvard.edu/abs/2019AJ....157..168D}
}

@ARTICLE{DellAntonio2020,
       author = {{dell'Antonio}, Ian and {Sohn}, Jubee and {Geller}, Margaret J. and {McCleary}, Jacqueline and {von der Linden}, Anja},
        title = "{Spectroscopic Tomography: A First Weak-lensing Detection Using Spectroscopic Redshifts Only}",
      journal = {\apj},
         year = 2020,
        month = nov,
       volume = {903},
       number = {1},
          eid = {64},
        pages = {64},
          doi = {10.3847/1538-4357/abb5ab},
       adsurl = {https://ui.adsabs.harvard.edu/abs/2020ApJ...903...64D}
}
\appendix

\section{redMaPPer photometric redshifts}
\label{sec:app_photoz_redmapper}

\begin{figure}
  \hspace*{2cm}
  \centering
  \includegraphics[width=0.85\textwidth]{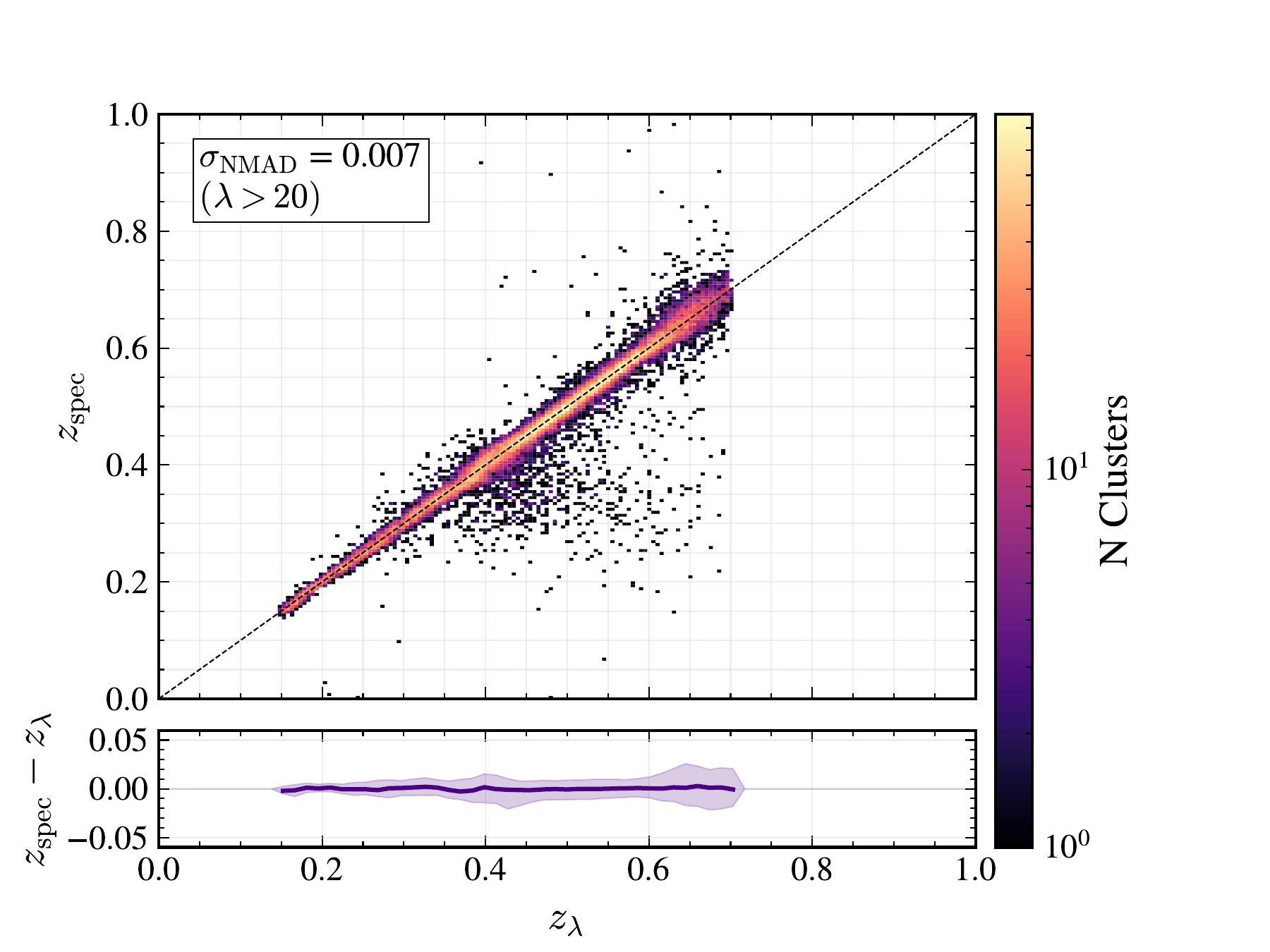}%
  \caption[Comparison of photometric and spectroscopic redshifts]{Comparison of photometric and spectroscopic redshifts of the lens galaxy clusters. We note that for this analysis, we exclude the lens selection criterion of being sufficiently far (1 Mpc) from the survey footprint edge, due to that criterion being important only for the lensing analysis. While the primary purpose of this work is assessing the impact of photometric redshift bias in \textit{source galaxies} on weak lensing, we can nevertheless use DESI to quantify bias in \redmapper{} \textit{(i.e., lens)} photometric redshifts. In the top panel, we show the density of clusters in the two-dimensional spectroscopic-photometric redshift parameter space with cluster BCG spectroscopic redshift on the $y$-axis and cluster photometric redshift on the $x$-axis. We find a normalized median absolute deviation of 0.007. In the bottom panel, we show the median difference $z_{\mathrm{spec}} - z_{\mathrm{phot}}$ and 16$^\mathrm{th}$ and $84^\mathrm{th}$ percentile intervals of the difference distribution.}
  \label{fig:rm-photoz-specz-comparison}
\end{figure}

We match the \eromapper{} catalog cluster brightest cluster galaxies (BCGs) to the DESI DR2 redshift catalog to assess \redmapper{} photometric redshift performance. We note that for this analysis, we exclude the lens selection criterion of being sufficiently far (1 Mpc) from the survey footprint edge, due to that criterion being motivated by removing edge effects from the lensing analysis. In Figure \ref{fig:rm-photoz-specz-comparison} we show BCG spectroscopic redshift vs. cluster photometric redshift and quantify the normalized median absolute deviation at $\sigma_{\mathrm{NMAD}} = 0.007$. Importantly, clusters can appear far from the unity line $y=x$ for any combination of the following reasons: the photo-$z$ is biased (as in most cases), the putative cluster galaxy is not a true cluster member, or the BCG is misidentified. In order to minimize the impact of lower credibility detections, we impose a $\lambda>20$ cut on the sample used in this figure, in contrast to the main analysis. This removes many low richness, intermediate redshift clusters from the outlier distribution. Including clusters down to $\lambda > 5$ increases $\sigma_{\mathrm{NMAD}}$ to $0.012$. Overall, our results are consistent with prior results showing \redmapper{} cluster photometric redshifts are robust to approximately the 0.01 to 0.02 level \citep{Rykoff2014}.

\section{Boost Factor}
\label{sec:app_boost}

\begin{figure}
  \hspace*{-0.3cm}
  \centering
  \includegraphics[width=0.75\textwidth]{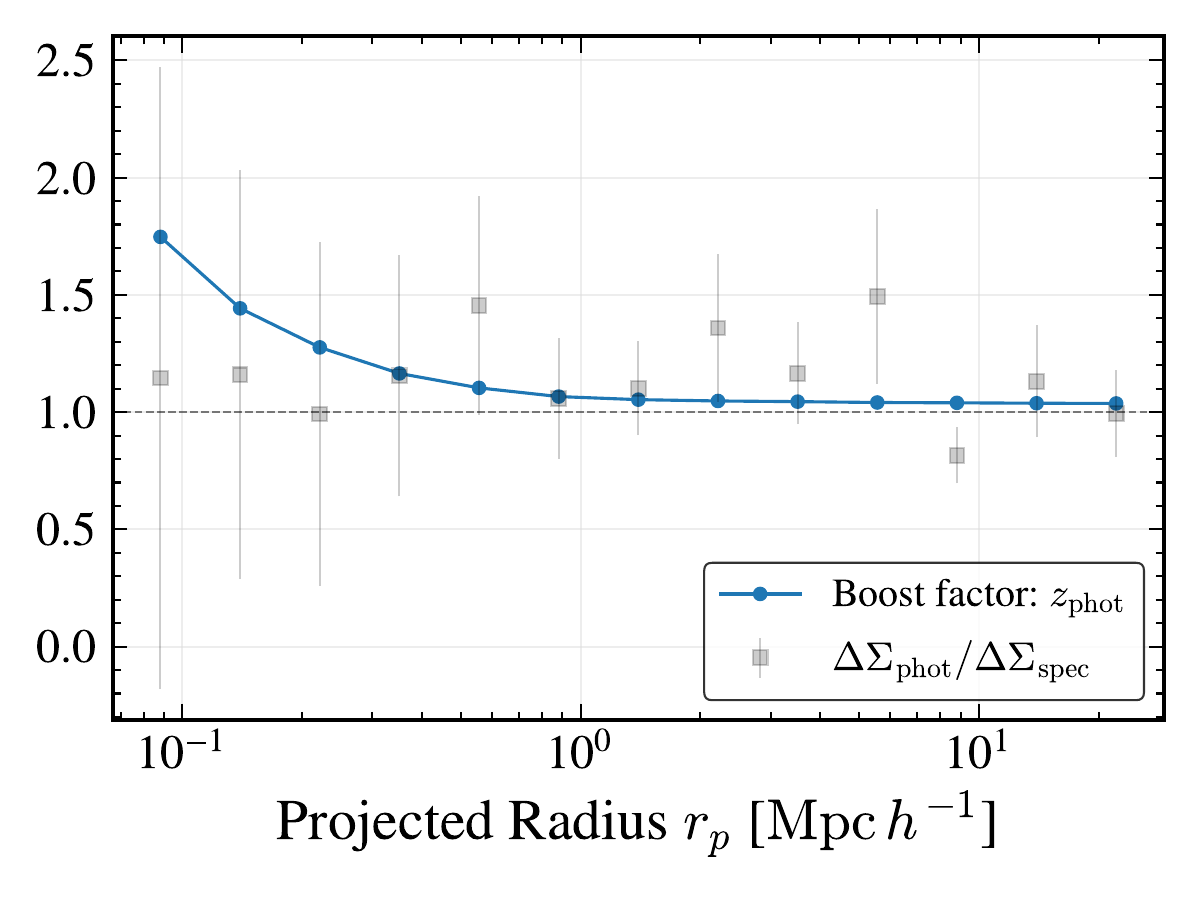}%
  \caption[Cluster lensing boost factor]{Boost factor for our fiducial cluster lensing measurement, shown alongside the observed ratio of spectrotomographic to photometric weak lensing. Our work highlights the critical importance of accurately estimating the boost factor. The absolute discrepancy between photometric and spectrotomographic lensing is largest where the boost factor becomes relevant.}
  \label{fig:boost-factor}
\end{figure}

\begin{figure}
  \hspace*{-0.5cm}
  \centering
  \includegraphics[width=0.75\textwidth]{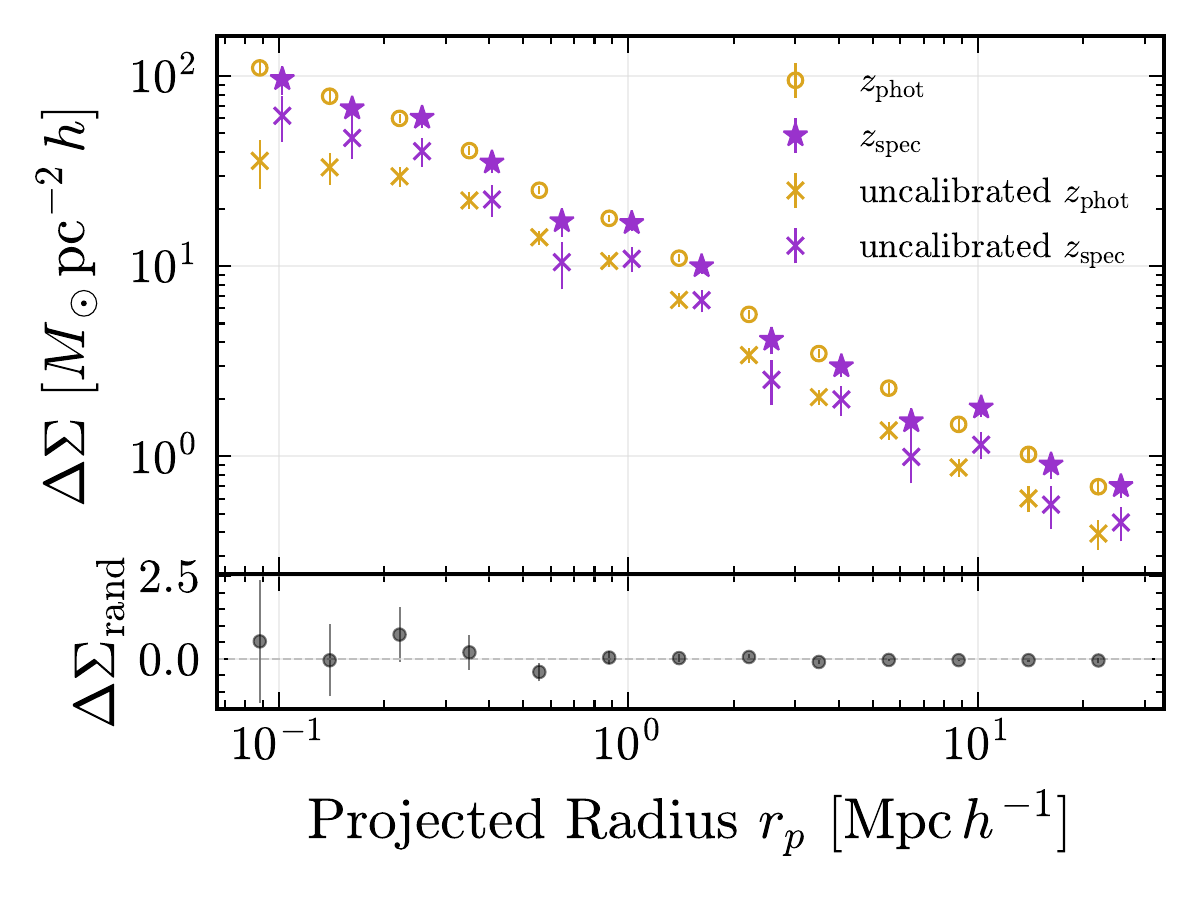}%
  \caption[Uncalibrated excess surface density]{Uncalibrated vs. calibrated excess surface density, showing the combined effects of all weighting terms. The signal around random points that is consistent with zero is subtracted from the uncalibrated signal along with the additional corrections described in \S \ref{sec:methods_lensing}.}
  \label{fig:esd-uncalib}
\end{figure}

Our comparison of photometric and spectrotomographic lensing implicitly carries a difference in the use of a boost factor. We show our boost factor in Figure \ref{fig:boost-factor}. We show the full impact of all corrections in excess surface density relative to the uncalibrated measurement in Figure \ref{fig:esd-uncalib}. 

In the photometric lensing cases, the excess surface density is scaled by the boost factor as in Eqn. \ref{eqn:delta_sigma_estimator}. For spectrotomographic lensing, since every source is behind each lens with a redshift differential of at least $z_s - z_l > 0.1$ there is no contamination of the source sample by cluster member galaxies. As a result in the spectrotomographic lensing case we set $b=1$. 

\clearpage

\section{Author Affiliations}
\label{sec:affiliations}
\makeatletter
\begin{list}{}{%
  \setlength{\leftmargin}{0.28cm}%
  \setlength{\labelsep}{0pt}%
  \setlength{\itemsep}{2pt}}
\the\affil@toks
\end{list}
\makeatother

\end{document}